\documentclass[a4paper,11pt]{article}
\usepackage{jheppub}
\usepackage{mathtools}
\usepackage{amsthm}
\usepackage{bm}
\usepackage{needspace}
\usepackage{placeins}
\usepackage{tikz}
\usetikzlibrary{decorations.pathmorphing,decorations.markings,arrows.meta,calc}

\allowdisplaybreaks[2]

\title{One-loop unifying relations for Born--Infeld theory from Berends--Giele currents}

\author{Xin Yan}

\affiliation{Institute of Particle Physics and Key Laboratory of Quark and Lepton Physics (MOE), Central China Normal University, Wuhan 430079, China}

\emailAdd{xinyan@mails.ccnu.edu.cn}

\abstract{We study unifying relations between Born--Infeld (BI) theory, the nonlinear sigma model (NLSM), and the special Galileon (SG). We extend tree-level amplitude relations to multiparticle currents. By sewing two off-shell external legs, we further establish unifying relations between one-loop integrands.}


\begin{document}
\maketitle
\flushbottom
\Needspace{12\baselineskip}

\section{Introduction}
\label{sec:intro}

Scattering amplitudes satisfy a rich variety of relations, both within individual theories and between different theories.
Within a given theory, color-ordered tree amplitudes may satisfy the Kleiss--Kuijf (KK) and Bern--Carrasco--Johansson (BCJ) relations~\cite{Kleiss:1988ne,Bern:2008qj}.
Between different theories, the Kawai--Lewellen--Tye (KLT) relations express gravity tree amplitudes as bilinear combinations of color-ordered gauge-theory tree amplitudes, while double-copy constructions based on color--kinematics duality relate gauge-theory amplitudes to gravity amplitudes~\cite{Kawai:1985xq,Bern:2010ue}.
Unifying relations, on the other hand, directly map amplitudes from one theory to another through differential operators~\cite{Cheung:2017ems,Zhou:2018wbo,Bollmann:2018edb}.

Born--Infeld (BI) theory, the nonlinear sigma model (NLSM), and the special Galileon (SG) are effective field theories with different field content and interactions. At tree level, acting on BI amplitudes with the trace operator combined with insertion operators yields color-ordered NLSM amplitudes, while combining the trace operator with longitudinal operators yields SG amplitudes~\cite{Cheung:2017ems}. Both tree-level unifying relations can be derived in the Cachazo--He--Yuan (CHY) formalism~\cite{Zhou:2018wbo,Bollmann:2018edb,Cachazo:2013hca,Cachazo:2013iea,Cachazo:2014xea}.

Berends--Giele (BG) recursion~\cite{Berends:1987me} constructs multiparticle currents recursively from lower-point currents, organizing the contributions of tree-level Feynman diagrams. The corresponding recursion relations can also be derived through a perturbiner expansion of the classical equations of motion~\cite{Selivanov:1999as,Lee:2015upy,Mafra:2015vca,Mizera:2018jbh,Jusinskas:2026pert}. Similar multiparticle recursion methods have been used to solve the Einstein equations perturbatively~\cite{Gomez:2021einstein,Cho:2021gravity} and to construct BG currents in higher-derivative gauge theories~\cite{Chattopadhyay:2026hd}. In Yang--Mills (YM) theory, the generating functional approach to recursion can also be extended to arbitrary loop order~\cite{Kim:1996recursion}. BG currents have also been used to compute one-loop same-helicity amplitudes in YM theory~\cite{Chattopadhyay:2021udc} and to study celestial amplitudes and their operator product expansions~\cite{Tao:2023wls,Chattopadhyay:2024rha}. Earlier work established off-shell amplitude relations in the NLSM~\cite{Chen:2013fya,Chen:2014dfa,Chen:2016off} and investigated differential operators acting on BG currents and off-shell relations between theories~\cite{Tao:2022nqc,Chen:2023bji,Wu:2021exa,Tao:2023btd,Tao:2024vlo}. In particular, ref.~\cite{Mizera:2018jbh} derived multiparticle-current recursion relations for BI, NLSM, and SG and studied KLT-type off-shell double-copy relations among these theories. These recursion relations provide a starting point for studying the action of transmutation operators off shell.

At loop level, the KLT and BCJ relations and color--kinematics duality have seen further developments~\cite{He:2016mzd,Stieberger:2022lss,Boels:2013bi,Bern:2013yya,Bern:2019prr}.
Related studies have also extended to multiloop integrands and amplitudes in effective field theories such as the NLSM and BI~\cite{Edison:2023qvg,Carrasco:2023emu}, while the one-loop amplitude of SG has also been investigated~\cite{Preucil:2019sgloop}.
Regarding loop-level unifying relations, tree-level unifying relations have been extended to one-loop integrands through the forward limit~\cite{Zhou:2021kzv,Zhou:2022orv}.
In particular, ref.~\cite{Zhou:2021kzv} established a one-loop unifying relation between BI and SG.
On the other hand, constructing loop diagrams by sewing off-shell external legs of tree-level Feynman diagrams~\cite{Gomez:2022dzk,Gomez:2024xec} provides a more direct and natural approach to studying higher-loop amplitudes~\cite{Tao:2025biad,Tao:2025lhi,Tao:2026ym}.
This method has also been used to study unifying relations between one-loop integrands; see refs.~\cite{Chen:2023bji,Guo:2026ym}.

We employ the $(X,Y,Z)$ representation of BI, NLSM, and SG~\cite{Mizera:2018jbh,Cheung:2016prv,Cheung:2017yef}. In this representation, NLSM and SG contain only cubic interactions, whereas BI contains both cubic and quartic interactions. We show that contributions from BI quartic vertices vanish in the current contractions considered here after the trace operator and the corresponding insertion or longitudinal operators act. The insertion operators also eliminate terms incompatible with the specified color ordering, so that the surviving contributions match the NLSM Berends--Giele recursion relations term by term. All external legs may be off-shell in the resulting BI--NLSM $Y$- and $X$-current relations. The BI--SG current relations require the external $Z$ legs to be on-shell and allow the two $Y$ legs to be off-shell. The trace and longitudinal operators directly give the $Y$-current relation. The $X$-current relation contains a difference term fixed by a recursion relation. This term vanishes when the on-shell amplitude is extracted.

Starting from these two tree-level $Y$-current relations, we sew two off-shell $Y$ legs to derive the corresponding one-loop transmutation operators and establish diagram-by-diagram unifying relations between the integrands of $Y$-loop diagrams (one-loop Feynman diagrams whose loop propagators are all $YY$ propagators). We verify these relations through four-point bubble, triangle, and box calculations.

The rest of the paper is organized as follows. Section~\ref{sec:currents} reviews the tree-level transmutation operators and the multiparticle-current recursion relations for the three theories. Section~\ref{sec:tree} establishes the tree-level current relations between BI and NLSM and between BI and SG. Section~\ref{sec:oneloop} derives the one-loop transmutation operators through off-shell sewing and presents four-point Feynman-diagram examples.

\section{Preliminaries}
\label{sec:currents}

\subsection{Tree-level transmutation operators}
\label{subsec:overview}

Transmutation operators relate scattering amplitudes in different theories by differentiating with respect to Lorentz inner products that involve external polarization vectors~\cite{Cheung:2017ems,Zhou:2018wbo,Bollmann:2018edb}. We use $a,b,i,j$ for external-leg labels and denote the momentum and polarization vector of leg $a$ by $k_a$ and $\epsilon_a^\mu$, respectively. In applying the transmutation operators, we treat $\epsilon_a\cdot\epsilon_b$, $\epsilon_a\cdot k_b$, and $k_a\cdot k_b$ as independent variables.

We first introduce the three types of differential operators used in this paper.

The trace operator is defined by

\begin{equation}
    T_{ab} := \frac{\partial}{\partial(\epsilon_a\cdot\epsilon_b)} \,.
    \label{eq:trace_op_def}
\end{equation}

The insertion operator is defined by

\begin{equation}
    \mathcal{T}_{ijk} := \frac{\partial}{\partial(k_i\cdot\epsilon_j)} - \frac{\partial}{\partial(k_k\cdot\epsilon_j)} \,.
    \label{eq:insertion_op_def}
\end{equation}

The insertion operator $\mathcal T_{ijk}$ can be understood
as inserting leg $j$ between two adjacent legs $i$ and $k$
in the existing color ordering. For a given color ordering
$\alpha=(\alpha_1,\ldots,\alpha_n)$, we first fix legs
$\alpha_1$ and $\alpha_n$ using the trace operator and then
successively insert legs $\alpha_2,\ldots,\alpha_{n-1}$,
obtaining the transmutation operator

\begin{equation}
    \mathcal{T}[\alpha] := T_{\alpha_1\alpha_n} \prod_{r=2}^{n-1} \mathcal{T}_{\alpha_{r-1}\alpha_r\alpha_n} \,,
    \label{eq:T_alpha_def}
\end{equation}

This operator maps the BI tree-level amplitude to the NLSM tree-level amplitude with color ordering $\alpha$:

\begin{equation}
    A_{\text{NLSM}}(\alpha) = \mathcal{T}[\alpha]\, A_{\text{BI}} \,.
\end{equation}

For a given color ordering, the order of insertion is not
unique, but the corresponding transmutation operators give
the same result when acting on tree-level
amplitudes~\cite{Zhou:2022orv}. For example,
  \begin{equation}
  \mathcal T_{234}\mathcal T_{124}
   \mathcal T_{14}\mathcal A_{\mathrm{BI}}
  =
   \mathcal T_{123}\mathcal T_{134}
   \mathcal T_{14}\mathcal A_{\mathrm{BI}}.
  \end{equation}

The longitudinal operator is defined by

\begin{equation}
\begin{aligned}
\mathcal L_i^M
:=
\sum_{\substack{j\in M\\j\neq i}}
(k_i\cdot k_j)
\frac{\partial}{\partial(\epsilon_i\cdot k_j)},\quad
\mathcal L_R^M
:=
\prod_{i\in R}\mathcal L_i^M,
\end{aligned}
\label{eq:long_op_def}
\end{equation}

Here $M$ is a set of external-leg labels and $R\subseteq M$. We use the off-shell definition of ref.~\cite{Guo:2026ym}, with the $j=i$ term excluded from the sum. Since that term is proportional to $k_i^2$, omitting it does not affect the unifying relations between on-shell amplitudes. Taking $M$ to be the full set of external-leg labels, the tree-level amplitudes of BI and SG satisfy

\begin{equation}
    A_{\text{SG}} = \mathcal L_{M\setminus\{a,b\}}^M T_{ab}\, A_{\text{BI}} \,.
\end{equation}

where $a,b$ are any two distinct external-leg labels.

The three types of operators commute with one another. A BI multiparticle current is multilinear in the external polarization vectors. When two multiparticle currents have disjoint sets of external-leg labels, their contraction can be written as a polynomial in Lorentz inner products involving polarization vectors, with coefficients that are rational functions of momentum inner products. In this case the insertion and longitudinal operators act only on the factors that contain the relevant external polarization vector~\cite{Guo:2026ym}, and differentiating twice with respect to inner products involving the same external polarization vector gives zero.

\subsection{Multiparticle currents in BI}
\label{subsec:BI_currents}

Born--Infeld theory is a nonlinear extension of Maxwell electrodynamics. Its tree-level amplitudes can be obtained as a double copy of YM theory and NLSM~\cite{Cachazo:2014xea,Cheung:2017yef}. We use the $XYZ$ representation of section 4.2 in ref.~\cite{Mizera:2018jbh}. It contains two tensor fields $X^{\mu\bar\mu}$ and $Z^{\mu\bar\mu}$ and one vector field $Y^\mu$, with only cubic and quartic interactions. Following the index conventions of ref.~\cite{Mizera:2018jbh}, we use $\mu,\nu,\ldots$ and $\bar\mu,\bar\nu,\ldots$ to distinguish the two sets of Lorentz indices.

The BI Lagrangian is
\begin{align*}
\mathcal L_{\mathrm{BI}}={}&X_{\mu\bar\mu}\Box Z^{\mu\bar\mu}
  +\frac12 Y_\mu\Box Y^\mu\\
 &+\frac{Z^{\mu\bar\nu}}{2\sqrt{2}}\Bigl[
    (\partial_\mu Y_\rho)(\partial_{\bar\nu}Y^\rho)
   +(\partial_{\bar\nu}Y_\mu)(\partial_\rho Y^\rho)
   -2(\partial_\rho Y_\mu)(\partial_{\bar\nu}Y^\rho)\\
 &\qquad+\bigl(\partial_\mu Z^{\rho\bar\sigma}
   -\partial^\rho Z_\mu{}^{\bar\sigma}\bigr)
     \bigl(\partial_{\bar\nu}X_{\rho\bar\sigma}
          -\partial_{\bar\sigma}X_{\rho\bar\nu}\bigr)\\
 &\qquad-Z^{\rho\bar\sigma}\partial_\mu
    \bigl(\partial_{\bar\nu}X_{\rho\bar\sigma}
         -\partial_{\bar\sigma}X_{\rho\bar\nu}\bigr)\Bigr]\\
 &+\frac{Z^{\mu\bar\nu}}{16}\Bigl[
   -Z_\mu{}^{\bar\rho}(\partial_{\bar\nu}Y_\sigma)
                         (\partial_{\bar\rho}Y^\sigma)
   -Z^{\rho\bar\sigma}(\partial_{\bar\nu}Y_\mu)
                        (\partial_{\bar\sigma}Y_\rho)\\
 &\qquad+2Z^{\rho\bar\sigma}(\partial_{\bar\nu}Y_\rho)
                              (\partial_{\bar\sigma}Y_\mu)\\
 &\qquad+2Z_\mu{}^{\bar\alpha}(\partial_{\bar\nu}Z^{\rho\bar\sigma})
    \bigl(\partial_{\bar\sigma}X_{\rho\bar\alpha}
         -\partial_{\bar\alpha}X_{\rho\bar\sigma}\bigr)\\
 &\qquad+2Z^{\rho\bar\sigma}(\partial_{\bar\sigma}Z_\mu{}^{\bar\alpha})
    \bigl(\partial_{\bar\nu}X_{\rho\bar\alpha}
         -\partial_{\bar\alpha}X_{\rho\bar\nu}\bigr)\Bigr].
\end{align*}

The three fields admit the perturbiner expansions~\cite{Mizera:2018jbh}
\[
\begin{aligned}
X^{\mu\bar\mu}(x)
=\sum_{P\neq\varnothing}
X_P^{\mu\bar\mu}e^{k_P\cdot x},\,
Y^\mu(x)
=\sum_{P\neq\varnothing}
Y_P^\mu e^{k_P\cdot x},\,
Z^{\mu\bar\mu}(x)
=\sum_{P\neq\varnothing}
Z_P^{\mu\bar\mu}e^{k_P\cdot x}.
\end{aligned}
\]
For convenience, we absorb the factor of $i$ into the momenta.

BI is an Abelian gauge theory without a color-ordering structure, so the subscript $P$ of a multiparticle current denotes a set of external-leg labels and is independent of their order. The total momentum $k_P$ of the external legs in $P$ is $\sum_{a\in P}k_a$.
All external momenta are taken to be outgoing.
In the recursion relations below, the sum $\sum_{P=Q\sqcup R}$ runs over all pairs satisfying
$Q\cup R=P$ and $Q\cap R=\varnothing$,
with $Q,R$ both nonempty. The pairs $(Q,R)$ are ordered~\cite{Mizera:2018jbh,Tao:2023btd}, so $(Q,R)$ and $(R,Q)$ are counted separately. Likewise, $\sum_{P=Q\sqcup R\sqcup S}$ denotes a sum over ordered triples of pairwise disjoint nonempty subsets with union $P$, written as $(Q,R,S)$. The sums over partitions into two and three subsets arise from cubic and quartic interactions, respectively.

For consistent terminology, we choose an ordering
$P=p_1p_2\cdots p_m$ of the external-leg label set
of a BI multiparticle current and call it an
ordered word. A subword of $P$ is an ordered word obtained by selecting labels and retaining their relative order. If those labels occupy consecutive positions in $P$, the subword is contiguous.

When all external legs labeled by $P$ are on shell,
the coefficients $X_P^{\mu\bar\mu}$, $Y_P^\mu$,
and $Z_P^{\mu\bar\mu}$ are the usual
Berends--Giele (BG) currents.
When the external legs labeled by $P$
are not all required to be on shell,
the corresponding coefficients are called
multiparticle currents.

The multiparticle-current recursion relations are obtained
by substituting the perturbiner expansions into the equations
of motion and matching the corresponding coefficients.
For BI, these relations are

\begin{align}
    X_P^{\mu\bar{\mu}}
    &= -\frac{1}{2\sqrt{2}\,k_P^2} \sum_{P=Q\sqcup R}
       \Bigl[ (k_Q^\mu - k_R^\mu) Z_Q^{\rho\bar{\sigma}} \bigl( k_R^{\bar{\mu}} X_{R\rho\bar{\sigma}} - k_{R\bar{\sigma}} X_{R\rho}{}^{\bar{\mu}} \bigr) \nonumber\\
    &\hphantom{{}= -\frac{1}{2\sqrt{2}\,k_P^2} \sum_{P=Q\sqcup R} \Bigl[}
       - (k_{Q\rho} + 2k_{R\rho}) Z_Q^{\rho\bar{\sigma}} \bigl( k_{R\bar{\sigma}} X_R^{\mu\bar{\mu}} - k_R^{\bar{\mu}} X_R{}^\mu{}_{\bar{\sigma}} \bigr) \nonumber\\
    &\hphantom{{}= -\frac{1}{2\sqrt{2}\,k_P^2} \sum_{P=Q\sqcup R} \Bigl[}
       - (2k_{Q\rho} + k_{R\rho}) Z_Q^{\mu\bar{\sigma}} \bigl( k_R^{\bar{\mu}} X_R{}^\rho{}_{\bar{\sigma}} - k_{R\bar{\sigma}} X_R^{\rho\bar{\mu}} \bigr) \nonumber\\
    &\hphantom{{}= -\frac{1}{2\sqrt{2}\,k_P^2} \sum_{P=Q\sqcup R} \Bigl[}
       + k_Q^\mu k_R^{\bar{\mu}} Y_{Q\rho} Y_R^\rho + k_Q^{\bar{\mu}} k_{R\rho} Y_Q^\mu Y_R^\rho - 2 k_{Q\rho} k_R^{\bar{\mu}} Y_Q^\mu Y_R^\rho \Bigr] \nonumber\\[1pt]
    &\quad -\frac{1}{8\,k_P^2} \sum_{P=Q\sqcup R\sqcup S}
       \Bigl[ k_R^{\bar{\mu}} Z_Q^{\mu\bar{\alpha}} Z_R^{\rho\bar{\sigma}} \bigl( k_{S\bar{\sigma}} X_{S\rho\bar{\alpha}} - k_{S\bar{\alpha}} X_{S\rho\bar{\sigma}} \bigr) \nonumber\\
    &\hphantom{\quad -\frac{1}{8\,k_P^2} \sum_{P=Q\sqcup R\sqcup S} \Bigl[}
       + k_{R\bar{\rho}} Z_Q^{\mu\bar{\rho}} Z_R^{\rho\bar{\sigma}} \bigl( k_{S\bar{\sigma}} X_{S\rho}{}^{\bar{\mu}} - k_S^{\bar{\mu}} X_{S\rho\bar{\sigma}} \bigr) \nonumber\\
    &\hphantom{\quad -\frac{1}{8\,k_P^2} \sum_{P=Q\sqcup R\sqcup S} \Bigl[}
       - k_{P\bar{\rho}} Z_Q^{\rho\bar{\rho}} Z_{R\rho}{}^{\bar{\alpha}} \bigl( k_S^{\bar{\mu}} X_S{}^\mu{}_{\bar{\alpha}} - k_{S\bar{\alpha}} X_S^{\mu\bar{\mu}} \bigr) \nonumber\\
    &\hphantom{\quad -\frac{1}{8\,k_P^2} \sum_{P=Q\sqcup R\sqcup S} \Bigl[}
       + k_{R\bar{\rho}} Z_Q^{\rho\bar{\rho}} Z_R^{\mu\bar{\alpha}} \bigl( k_S^{\bar{\mu}} X_{S\rho\bar{\alpha}} - k_{S\bar{\alpha}} X_{S\rho}{}^{\bar{\mu}} \bigr) \nonumber\\
    &\hphantom{\quad -\frac{1}{8\,k_P^2} \sum_{P=Q\sqcup R\sqcup S} \Bigl[}
       + k_R^{\bar{\mu}} Z_Q^{\rho\bar{\sigma}} Z_{R\rho}{}^{\bar{\alpha}} \bigl( k_{S\bar{\sigma}} X_S{}^\mu{}_{\bar{\alpha}} - k_{S\bar{\alpha}} X_S{}^\mu{}_{\bar{\sigma}} \bigr) \nonumber\\
    &\hphantom{\quad -\frac{1}{8\,k_P^2} \sum_{P=Q\sqcup R\sqcup S} \Bigl[}
       - k_{P\bar{\rho}} Z_Q^{\mu\bar{\sigma}} Z_R^{\rho\bar{\rho}} \bigl( k_{S\bar{\sigma}} X_{S\rho}{}^{\bar{\mu}} - k_S^{\bar{\mu}} X_{S\rho\bar{\sigma}} \bigr) \nonumber\\
    &\hphantom{\quad -\frac{1}{8\,k_P^2} \sum_{P=Q\sqcup R\sqcup S} \Bigl[}
       - k_R^{\bar{\mu}} k_{S\bar{\sigma}} Z_Q^{\mu\bar{\sigma}} Y_{R\rho} Y_S^\rho - k_R^{\bar{\mu}} k_{S\bar{\sigma}} Z_Q^{\rho\bar{\sigma}} Y_R^\mu Y_{S\rho} \nonumber\\
    &\hphantom{\quad -\frac{1}{8\,k_P^2} \sum_{P=Q\sqcup R\sqcup S} \Bigl[}
       + 2 k_R^{\bar{\mu}} k_{S\bar{\sigma}} Z_Q^{\rho\bar{\sigma}} Y_{R\rho} Y_S^\mu \Bigr]\,,
    \label{eq:BI_X_rec}
\end{align}

\begin{align}
    Y_P^\mu
    &= \frac{1}{2\sqrt{2}\,k_P^2} \sum_{P=Q\sqcup R}
       \Bigl[ (k_{P\rho} k_{R\bar{\mu}} + k_{P\bar{\mu}} k_{R\rho}) Z_Q^{\rho\bar{\mu}} Y_R^\mu + k_P^\mu k_{R\bar{\mu}} Z_Q^{\rho\bar{\mu}} Y_{R\rho} \nonumber\\
    &\hphantom{{}= \frac{1}{2\sqrt{2}\,k_P^2} \sum_{P=Q\sqcup R} \Bigl[}
       + k_{P\bar{\mu}} k_{R\rho} Z_Q^{\mu\bar{\mu}} Y_R^\rho - 2 k_{P\rho} k_{R\bar{\mu}} Z_Q^{\mu\bar{\mu}} Y_R^\rho - 2 k_{P\bar{\mu}} k_R^\mu Z_Q^{\rho\bar{\mu}} Y_{R\rho} \Bigr] \nonumber\\[1pt]
    &\quad + \frac{1}{8\,k_P^2} \sum_{P=Q\sqcup R\sqcup S} k_{P\bar{\mu}} k_{S\bar{\rho}}
       \Bigl[ -Z_Q^{\rho\bar{\mu}} Z_{R\rho}{}^{\bar{\rho}} Y_S^\mu - Z_Q^{\mu\bar{\mu}} Z_R^{\rho\bar{\rho}} Y_{S\rho} + 2 Z_Q^{\rho\bar{\mu}} Z_R^{\mu\bar{\rho}} Y_{S\rho} \Bigr]\,,
    \label{eq:BI_Y_rec}
\end{align}

and

\begin{align}
    Z_P^{\mu\bar{\mu}}
    &= \frac{1}{2\sqrt{2}\,k_P^2} \sum_{P=Q\sqcup R} k_{P\bar{\sigma}}
       \Bigl[ (k_{Q\rho} + 2k_{R\rho}) \bigl( Z_Q^{\rho\bar{\sigma}} Z_R^{\mu\bar{\mu}} - Z_Q^{\rho\bar{\mu}} Z_R^{\mu\bar{\sigma}} \bigr) \nonumber\\
    &\hphantom{{}= \frac{1}{2\sqrt{2}\,k_P^2} \sum_{P=Q\sqcup R} k_{P\bar{\sigma}} \Bigl[}
       - k_R^\mu \bigl( Z_Q^{\rho\bar{\sigma}} Z_{R\rho}{}^{\bar{\mu}} - Z_Q^{\rho\bar{\mu}} Z_{R\rho}{}^{\bar{\sigma}} \bigr) \Bigr] \nonumber\\[1pt]
    &\quad + \frac{1}{8\,k_P^2} \sum_{P=Q\sqcup R\sqcup S} k_{P\bar{\sigma}} k_{S\bar{\rho}}
       \Bigl[ Z_Q^{\rho\bar{\rho}} Z_{R\rho}{}^{\bar{\mu}} Z_S^{\mu\bar{\sigma}} + Z_Q^{\rho\bar{\sigma}} Z_R^{\mu\bar{\rho}} Z_{S\rho}{}^{\bar{\mu}} \nonumber\\
    &\hphantom{\quad + \frac{1}{8\,k_P^2} \sum_{P=Q\sqcup R\sqcup S} k_{P\bar{\sigma}} k_{S\bar{\rho}} \Bigl[}
       - Z_Q^{\rho\bar{\rho}} Z_{R\rho}{}^{\bar{\sigma}} Z_S^{\mu\bar{\mu}} - Z_Q^{\rho\bar{\mu}} Z_R^{\mu\bar{\rho}} Z_{S\rho}{}^{\bar{\sigma}} \Bigr]\,.
    \label{eq:BI_Z_rec}
\end{align}

In the $XYZ$ representation, different choices of external states yield the same on-shell tree-level amplitude~\cite{Mizera:2018jbh}. We choose two external $Y$ states and $n-2$ external $Z$ states. The corresponding single-particle currents are

\begin{equation}
(X_a^{\mu\bar\mu},Y_a^\mu,Z_a^{\mu\bar\mu})
=
\begin{cases}
(0,\epsilon_a^\mu,0),
& a\text{ is a }Y\text{ leg},\\
(0,0,\epsilon_a^\mu k_a^{\bar\mu}),
& a\text{ is a }Z\text{ leg}.
\end{cases}
\label{eq:BI_1pt}
\end{equation}

The single-particle boundary conditions~\eqref{eq:BI_1pt} and the recursion relations~\eqref{eq:BI_X_rec}--\eqref{eq:BI_Z_rec} imply by induction that $Z_P$ can be nonzero only if $P$ contains no $Y$ legs, $Y_P$ only if $P$ contains exactly one $Y$ leg, and $X_P$ only if $P$ contains exactly two $Y$ legs. Moreover, all free barred Lorentz indices in the multiparticle currents are carried by momenta. The external polarization vectors carry indices of the first set only, so the transmutation operators differentiate only with respect to polarization inner products involving that set of indices. We use these properties below to identify the contributing recursion terms.

\subsection{Multiparticle currents in NLSM and SG}
\label{subsec:NLSM_SG_currents}

\paragraph{Cubic $XYZ$ representation of NLSM.}
This representation contains two vector fields $X^\mu,Z^\mu$ and a scalar field $Y$. All three transform in the adjoint representation of the flavor group~\cite{Mizera:2018jbh,Cheung:2016prv,Cheung:2017yef}. To match the normalization of the NLSM multiparticle currents to the BI transmutation result, we multiply the cubic interactions of the NLSM action in ref.~\cite{Mizera:2018jbh} by $-1/2$ and denote the corresponding color-stripped multiparticle currents by $(\bar X_P^\mu,\bar Y_P,\bar Z_P^\mu)$.

With this normalization, the NLSM Lagrangian is
\begin{align*}
\mathcal L_{\mathrm{NLSM}}=\operatorname{Tr}\Bigl[
  X_\mu\Box Z^\mu+\frac12Y\Box Y-\frac{1}{2\sqrt{2}}(\partial_\mu X_\nu-\partial_\nu X_\mu)
     [Z^\mu,Z^\nu]
   -\frac{1}{2\sqrt{2}}Z^\mu[Y,\partial_\mu Y]\Bigr].
\end{align*}

The three fields have the perturbiner expansions~\cite{Mizera:2018jbh}
\[
\begin{aligned}
X^\mu(x)
=\sum_{P\neq\varnothing}
\bar X_P^\mu T^{a_P}e^{k_P\cdot x},\,
Y(x)
=\sum_{P\neq\varnothing}
\bar Y_P T^{a_P}e^{k_P\cdot x},\,
Z^\mu(x)
=\sum_{P\neq\varnothing}
\bar Z_P^\mu T^{a_P}e^{k_P\cdot x},
\end{aligned}
\]
where
\[
T^{a_P}
=T^{a_{p_1}}\cdots T^{a_{p_m}},
\qquad P=p_1\cdots p_m,
\]
and $T^{a_{p_i}}$ are the flavor-group generators.

The corresponding multiparticle-current recursion relations are

\begin{align}
    \bar{X}_P^\mu &= \frac{1}{\sqrt{2}\,k_P^2} \sum_{P=QR} \Bigl[ k_R^\mu \bar{Z}_{Q\nu} \bar{X}_R^\nu - k_Q^\mu \bar{X}_{Q\nu} \bar{Z}_R^\nu + k_{Q\nu} \bar{Z}_R^\nu \bar{X}_Q^\mu - k_{R\nu} \bar{Z}_Q^\nu \bar{X}_R^\mu + \frac{1}{2}(k_R^\mu - k_Q^\mu)\bar{Y}_Q \bar{Y}_R \Bigr] \,,
    \label{eq:NLSM_X_rec}
\end{align}

\begin{align}
    \bar{Y}_P &= \frac{1}{2\sqrt{2}\,k_P^2} \sum_{P=QR} \Big[ (2k_{Q\nu} + k_{R\nu}) \bar{Y}_Q \bar{Z}_R^\nu - (2k_{R\nu} + k_{Q\nu}) \bar{Z}_Q^\nu \bar{Y}_R \Big] \,,
    \label{eq:NLSM_Y_rec}
\end{align}

\begin{align}
    \bar{Z}_P^\mu &= \frac{1}{\sqrt{2}\,k_P^2} \sum_{P=QR} k_{P\nu} \big( \bar{Z}_Q^\mu \bar{Z}_R^\nu - \bar{Z}_Q^\nu \bar{Z}_R^\mu \big) \,.
    \label{eq:NLSM_Z_rec}
\end{align}

For the NLSM, we work with color-stripped multiparticle currents. Their subscript $P=p_1p_2\cdots p_m$ records the chosen color ordering. In the recursion relations above, $\sum_{P=QR}$ denotes a sum over all splits of the ordered word $P$ into two nonempty contiguous subwords $Q,R$ in their original order~\cite{Mizera:2018jbh,Guo:2026ym}.

The corresponding single-particle currents are

\[
(\bar X_a^\mu,\bar Y_a,\bar Z_a^\mu)
=
\begin{cases}
(0,1,0),&a\text{ is a }Y\text{ leg},\\
(0,0,k_a^\mu),&a\text{ is a }Z\text{ leg}.
\end{cases}
\]

The single-particle boundary conditions and the recursion relations above imply by induction that $\bar Z_P$ can be nonzero only if $P$ contains no $Y$ legs, $\bar Y_P$ only if $P$ contains exactly one $Y$ leg, and $\bar X_P$ only if $P$ contains exactly two $Y$ legs.

\paragraph{Cubic $XYZ$ representation of SG.}
SG likewise admits an $XYZ$ representation with only cubic interactions, in which $X^{\mu\bar\mu}$ and $Z^{\mu\bar\mu}$ are tensor fields and $Y$ is a scalar field~\cite{Mizera:2018jbh,Cheung:2016prv}. To match the unifying relations between BI and SG, we multiply the cubic interactions in section 4.1 of ref.~\cite{Mizera:2018jbh} by $-1/(4\sqrt2)$ and denote the corresponding multiparticle currents by $(\hat X_P^{\mu\bar\mu},\hat Y_P,\hat Z_P^{\mu\bar\mu})$.

With this normalization, the SG Lagrangian is
\begin{align*}
\mathcal L_{\mathrm{SG}}={}&X_{\mu\bar\mu}\Box Z^{\mu\bar\mu}+\frac12Y\Box Y\\
 &-\frac{1}{2\sqrt{2}} Z^{\mu\bar\mu}Z^{\nu\bar\nu}
   \bigl(\partial_\mu\partial_{\bar\mu}X_{\nu\bar\nu}
        +\partial_\nu\partial_{\bar\nu}X_{\mu\bar\mu}
        -\partial_\mu\partial_{\bar\nu}X_{\nu\bar\mu}
        -\partial_\nu\partial_{\bar\mu}X_{\mu\bar\nu}\bigr)\\
 &-\frac{1}{4\sqrt{2}}Z^{\mu\bar\nu}
  \bigl(Y\partial_\mu\partial_{\bar\nu}Y
       -(\partial_\mu Y)(\partial_{\bar\nu}Y)\bigr).
\end{align*}

The three fields have the perturbiner expansions~\cite{Mizera:2018jbh}
\[
\begin{aligned}
X^{\mu\bar\mu}(x)
=\sum_{P\neq\varnothing}
\hat X_P^{\mu\bar\mu}e^{k_P\cdot x},\,
Y(x)
=\sum_{P\neq\varnothing}
\hat Y_P e^{k_P\cdot x},\,
Z^{\mu\bar\mu}(x)
=\sum_{P\neq\varnothing}
\hat Z_P^{\mu\bar\mu}e^{k_P\cdot x}.
\end{aligned}
\]

{\emergencystretch=3em Without requiring the external $Z$ legs to satisfy
the on-shell conditions, the SG multiparticle-current
recursion relations are\par}

\begin{align}
    \hat{X}_P^{\mu\bar{\mu}} &= -\frac{1}{4\sqrt{2}\,k_P^2} \sum_{P=Q\sqcup R} \Big[ 4 k_R^\mu k_{R\bar{\nu}} \hat{Z}_Q^{\nu\bar{\nu}} \hat{X}_{R\nu}{}^{\bar{\mu}} + 4 k_{R\nu} k_R^{\bar{\mu}} \hat{Z}_Q^{\nu\bar{\nu}} \hat{X}_R{}^\mu{}_{\bar{\nu}} \nonumber\\
    &\qquad - 4 k_R^\mu k_R^{\bar{\mu}} \hat{Z}_Q^{\nu\bar{\nu}} \hat{X}_{R\nu\bar{\nu}} - 4 k_{R\nu} k_{R\bar{\nu}} \hat{Z}_Q^{\nu\bar{\nu}} \hat{X}_R^{\mu\bar{\mu}} + (k_Q^\mu - k_R^\mu) k_R^{\bar{\mu}} \hat{Y}_Q \hat{Y}_R \Big] \,,
    \label{eq:SG_X_raw}
\end{align}

\begin{align}
    \hat{Y}_P &= \frac{1}{4\sqrt{2}\,k_P^2} \sum_{P=Q\sqcup R} \big( 4 k_{R\nu} k_{R\bar{\nu}} + 2 k_{Q\nu} k_{R\bar{\nu}} + 2 k_{R\nu} k_{Q\bar{\nu}} + k_{Q\nu} k_{Q\bar{\nu}} \big) \hat{Z}_Q^{\nu\bar{\nu}} \hat{Y}_R \,,
    \label{eq:SG_Y_raw}
\end{align}

\begin{align}
    \hat{Z}_P^{\mu\bar{\mu}} &= -\frac{1}{\sqrt{2}\,k_P^2} \sum_{P=Q\sqcup R} k_{P\nu} k_{P\bar{\nu}} \big( \hat{Z}_Q^{\mu\bar{\nu}} \hat{Z}_R^{\nu\bar{\mu}} - \hat{Z}_Q^{\mu\bar{\mu}} \hat{Z}_R^{\nu\bar{\nu}} \big) \,.
    \label{eq:SG_Z_raw}
\end{align}

The subscripts of the SG multiparticle currents also denote sets of external-leg labels, and the SG recursion relations use the same convention for sums over ordered partitions as BI. The corresponding single-particle currents are

\[
(\hat X_a^{\mu\bar\mu},\hat Y_a,\hat Z_a^{\mu\bar\mu})
=
\begin{cases}
(0,1,0),&a\text{ is a }Y\text{ leg},\\
(0,0,k_a^\mu k_a^{\bar\mu}),
&a\text{ is a }Z\text{ leg}.
\end{cases}
\]

Similarly, the single-particle boundary conditions and the recursion relations imply by induction that $\hat Z_P$ can be nonzero only if $P$ contains no $Y$ legs, $\hat Y_P$ only if $P$ contains exactly one $Y$ leg, and $\hat X_P$ only if $P$ contains exactly two $Y$ legs.

When all external $Z$ legs are on-shell, multiparticle currents containing only $Z$ legs satisfy a transversality condition in each set of Lorentz indices:

\begin{equation}
    k_{Q\nu} \hat Z_Q^{\nu\bar{\mu}} = 0 \,, \qquad k_{Q\bar{\nu}} \hat Z_Q^{\mu\bar{\nu}} = 0 \,.
    \label{eq:SG_Z_transverse}
\end{equation}
The two external $Y$ legs are still allowed to be off shell.

We adopt the following recursion relations for SG. For the $X$ current, we retain the recursion in eq.~\eqref{eq:SG_X_raw}. The $Y$- and $Z$-current recursions are recast using the transversality conditions. By gauge invariance of the transmutation operators, this recasting does not affect the unifying relations.

\begin{align}
\begin{aligned}
\hat X_P^{\mu\bar\mu}
={}&-\frac{1}{\sqrt{2}\,k_P^2}
\sum_{P=Q\sqcup R}
\Big[
\hat Z_Q^{\rho\bar\sigma}
\big(
k_R^\mu k_{R,\bar\sigma}
\hat X_{R,\rho}{}^{\bar\mu}
+k_{R,\rho}k_R^{\bar\mu}
\hat X_R^\mu{}_{\bar\sigma}\\
&\qquad
-k_R^\mu k_R^{\bar\mu}
\hat X_{R,\rho\bar\sigma}
-k_{R,\rho}k_{R,\bar\sigma}
\hat X_R^{\mu\bar\mu}
\big)
+\frac14(k_Q^\mu-k_R^\mu)
k_R^{\bar\mu}\hat Y_Q\hat Y_R
\Big].
\end{aligned}
    \label{eq:SG_X_rec}
\end{align}

\begin{align}
    \hat{Y}_P &= \frac{1}{4\sqrt{2}\,k_P^2} \sum_{P=Q\sqcup R} \big( 4 k_{R\nu} k_{R\bar{\nu}} + 2 k_{R\nu} k_{Q\bar{\nu}} \big) \hat{Z}_Q^{\nu\bar{\nu}} \hat{Y}_R \,,
    \label{eq:SG_Y_rec}
\end{align}

\begin{align}
    \hat{Z}_P^{\mu\bar{\mu}} &= -\frac{1}{\sqrt{2}\,k_P^2} \sum_{P=Q\sqcup R} k_{Q\nu} k_{P\bar{\nu}} \big( \hat{Z}_Q^{\mu\bar{\nu}} \hat{Z}_R^{\nu\bar{\mu}} - \hat{Z}_Q^{\mu\bar{\mu}} \hat{Z}_R^{\nu\bar{\nu}} \big) \,.
    \label{eq:SG_Z_rec}
\end{align}

We use
eqs.~\eqref{eq:SG_X_rec}--\eqref{eq:SG_Z_rec}
to study the BI--SG multiparticle-current relations.
The on-shell conditions for the external $Z$ legs
have already been used to obtain these recursion relations.
No further simplifications using on-shell conditions
or total momentum conservation are made
in the subsequent calculations.

\section{Tree-level unifying relations between multiparticle currents}
\label{sec:tree}

In this section, we study the action of the trace, insertion, and longitudinal operators on BI multiparticle currents and establish tree-level unifying relations between BI and NLSM and between BI and SG.

We take external leg $n$ as the root leg and denote the labels of the remaining legs by $P$. For a tree-level amplitude with two external $Y$ states and the remaining legs in $Z$ states, different external legs can be chosen as the root~\cite{Mizera:2018jbh}. The multiparticle current is contracted with the single-particle current on the root leg. For a $Y$ root, the contraction is $Y_P\cdot Y_n$. For a $Z$ root, it is $X_P^{\mu\bar\mu}Z_{n,\mu\bar\mu}$. In either case, the contraction retains the root propagator. Removing that propagator and imposing the on-shell conditions and total momentum conservation yields the same tree-level amplitude for either root choice. We study unifying relations between these current contractions before extracting the amplitudes.

The BI--NLSM multiparticle-current relations allow all external legs to be off-shell. The BI--SG relations require the external $Z$ legs to be on-shell and allow the two $Y$ legs to be off-shell.

In both unifying relations, we first apply the trace operator $T_{ij}$ to the two $Y$ legs and then apply insertion or longitudinal operators to the remaining $Z$ legs. For the current contractions considered in this section, any term from a quartic vertex in the BI recursion that survives the action of the trace operator still contains a polarization inner product $\epsilon_a\cdot\epsilon_b$ between $Z$ legs. The subsequent insertion or longitudinal derivatives cannot remove the remaining inner product of two polarization vectors. Since the current contraction is linear in each external polarization, the full operator product annihilates these terms. The proof is given in appendix~\ref{app:ternary}.

\subsection{Current relations between BI and NLSM}
\label{sec:BI_NLSM}

We take the ordered word \(P=12\cdots(n-1)\), corresponding to tree-level color ordering \((1,2,\ldots,n)\). We label the two \(Y\) legs by \(i,j\), with \(i<j\), and define the two words
\begin{equation*}
I_{ij}=(i+1,\ldots,j-1),\qquad
I_{ji}=(j+1,\ldots,n,1,\ldots,i-1).
\end{equation*}

We also use cyclic contiguity. An ordered subword is cyclically contiguous if it is contiguous when \(n,1\) are treated as consecutive labels across the end of the word. For example, \(n-1,n,1,2,3\) is a cyclically contiguous subword with first label \(n-1\) and last label \(3\).

We define
\begin{equation}
\begin{aligned}
    T_a
    &:=
    \begin{cases}
        \mathcal T_{a-1,a,j},
        & i<a<j,\\
        \mathcal T_{j,a,a+1},
        & 1\leq a<i\ \text{or}\ j<a\leq n,
    \end{cases}\\
    T_M
    &:=\prod_{a\in M}T_a,\qquad
    \mathcal T[Pn]
    :=
    T_{(P\cup\{n\})\setminus\{i,j\}}
    T_{ij},
\end{aligned}
\label{eq:BI_NLSM_insertions}
\end{equation}
where $M$ contains only $Z$ legs.
When $a=n$, we set $a+1=1$.
The transmutation operator in eq.~\eqref{eq:BI_NLSM_insertions} corresponds to the following order of insertion: we first insert the legs of $I_{ij}$ from left to right and then those of $I_{ji}$ from right to left.
For $i=1$ and $j=n$, $\mathcal T[Pn]$ agrees with the operator defined in eq.~\eqref{eq:T_alpha_def} for $\alpha=Pn$.

\paragraph{\texorpdfstring{$Z$-current relation.}{Z-current relation}}

We first consider the action of the insertion operators on multiparticle currents containing only $Z$ legs. The following lemma is used to establish the unifying relations for $Y$ and $X$ currents.

\noindent\textbf{Lemma.}\enspace{}Let $M$ be a nonempty set of external-leg labels containing only $Z$ legs.
If $M$ forms a cyclically contiguous subword of $Pn$, the labels in $M$ lie entirely in either $I_{ij}$ or $I_{ji}$.
In the order of the corresponding word, we denote the first and last labels of $M$ by $\underline{M}$ and $\overline{M}$, respectively.
Then
\begin{equation}
\begin{aligned}
    T_M
    \left(k_{A,\mu} Z_M^{\mu\bar\nu}\right)
    =
    \begin{cases}
        \bigl(\mathbf 1_{\underline M-1\in A}-\mathbf 1_{j\in A}\bigr)
        \bar Z_M^{\bar\nu},
        & M\subseteq I_{ij},\ M\text{ is cyclically contiguous},\\
        \bigl(\mathbf 1_{j\in A}-\mathbf 1_{\overline M+1\in A}\bigr)
        \bar Z_M^{\bar\nu},
        & M\subseteq I_{ji},\ M\text{ is cyclically contiguous},\\
        0,
        & M\text{ is not cyclically contiguous}.
    \end{cases}
\end{aligned}
\label{eq:NLSM_Z_general}
\end{equation}
Here $\mathbf 1_{a\in A}$ is defined to be $1$ when $a\in A$ and $0$ otherwise.
In particular, for $j=n$, eq.~\eqref{eq:NLSM_Z_general} takes the following forms on the two sides of $i$. If the contiguous subword $M$ lies to the right of $i$, then
\begin{equation}
    T_M
    \left(k_{A\mu}Z_M^{\mu\bar\nu}\right)
    =
    \left(
        \mathbf 1_{\underline M-1\in A}
        -\mathbf 1_{n\in A}
    \right)
    \bar Z_M^{\bar\nu}.
\label{eq:NLSM_Z_right}
\end{equation}
If $M$ lies to the left of $i$, then
\begin{equation}
    T_M
    \left(k_{A\mu}Z_M^{\mu\bar\nu}\right)
    =
    \left(
        \mathbf 1_{n\in A}
        -\mathbf 1_{\overline M+1\in A}
    \right)
    \bar Z_M^{\bar\nu},
\label{eq:NLSM_Z_left}
\end{equation}

Since $Z_M$ involves only the momenta and polarization vectors of the external legs in $M$, when $M$ is not cyclically contiguous, at least two insertion operators differentiate only with respect to inner products between the corresponding polarizations and momenta outside $M$. Each monomial in $k_{A,\mu} Z_M^{\mu\bar\nu}$ contains at most one such inner product, so the action of the insertion operators gives zero.

When $M$ is a cyclically contiguous subword, a term in the BI recursion for the $Z$ current can contribute only if both $Q,R$ are cyclically contiguous subwords. For $M\subseteq I_{ij}$, only terms satisfying $M=RQ$ contribute. For $M\subseteq I_{ji}$, only those satisfying $M=QR$ contribute. Applying the induction hypothesis to the shorter $Z$ currents gives a recursion that agrees with the NLSM recursion~\eqref{eq:NLSM_Z_rec}. The complete proof is given in appendix~\ref{app:nlsm_z}.

\paragraph{\texorpdfstring{$Y$-current relation.}{Y-current relation}}

Let $Q,R$ be disjoint cyclically contiguous subwords of the color ordering $(1,2,\ldots,n)$ that contain the $Y$ legs $i\in Q$ and $j\in R$, respectively. All other external legs are $Z$ states. With all external legs allowed to be off-shell, we have
\begin{equation}
    T_{(Q\cup R)\setminus\{i,j\}}
    T_{ij}
    \left(Y_Q\cdot Y_R\right)
    =
    \bar Y_Q\bar Y_R.
\label{eq:lem8}
\end{equation}

Since $Y_Q$ and $Y_R$ carry disjoint sets of external-leg labels, $\epsilon_i\cdot\epsilon_j$ can arise only from the contraction of terms in $Y_Q$ proportional to $\epsilon_i^\mu$ with terms in $Y_R$ proportional to $\epsilon_j^\mu$. After the trace operator extracts the coefficient of $\epsilon_i\cdot\epsilon_j$, the insertion operators act separately on the corresponding factors in the two $Y$ currents. Applying eq.~\eqref{eq:NLSM_Z_general} and inducting on the lengths of the two $Y$ currents gives eq.~\eqref{eq:lem8}. The complete proof is given in appendix~\ref{app:nlsm_y}.

In particular, when the root leg $n$ is a $Y$ state, setting $Q=M$, $R=\{n\}$, and $j=n$ and using $\bar Y_n=1$ gives
\begin{equation}
    T_{M\setminus\{i\}}
    T_{in}
    \left(Y_M\cdot Y_n\right)
    =
    \bar Y_M.
\label{eq:BI_NLSM_Y}
\end{equation}
For $M=P$, we have
\[
    \mathcal T[Pn]
    \left(Y_P\cdot Y_n\right)
    =
    \bar Y_P.
\]

{\emergencystretch=3em To see how the insertion operators convert the BI recursion into the color-ordered NLSM recursion, we use eq.~\eqref{eq:BI_Y_rec} to expand the BI current, contract it with the single-particle current $Y_n$ of the root leg, and apply the trace operator $T_{in}$. Once the quartic contributions are eliminated, only the terms $Z_Q(Y_R\cdot Y_n)$ in partitions $M=Q\sqcup R$ with $i\in R$ can contribute. Equation~\eqref{eq:NLSM_Z_general} and the discussion of noncontiguous subwords in appendix~\ref{app:nlsm_z} show that the insertion operators further require both $Q,R$ to be contiguous subwords.\par}

Arranging the surviving contributions as $M=QR$ and using eqs.~\eqref{eq:NLSM_Z_right} and~\eqref{eq:NLSM_Z_left} together with eq.~\eqref{eq:lem8} for the corresponding subwords gives
\begin{equation}
\begin{aligned}
    T_{M\setminus\{i\}}
    T_{in}
    \left(Y_M\cdot Y_n\right)
    =
    \frac{1}{2\sqrt{2}k_M^2}
    \sum_{M=QR}
    \Big[
        (2k_Q+k_R)\cdot\bar Z_R\,\bar Y_Q
        -
        (2k_R+k_Q)\cdot\bar Z_Q\,\bar Y_R
    \Big]=\bar Y_M.
\end{aligned}
\label{eq:NLSM_Y_projected}
\end{equation}
The last equality follows from the NLSM recursion relation~\eqref{eq:NLSM_Y_rec} for the $Y$ current.

\paragraph{\texorpdfstring{$X$-current relation.}{X-current relation}}

Let $i<j<n$, let $R\subseteq P$ be a contiguous subword containing the two $Y$ legs $i,j$, and let $Q$ be a nonempty cyclically contiguous subword containing only $Z$ legs and disjoint from $R$. In $Pn$, the last label of $Q$ immediately precedes the first label of $R$, with $1$ allowed to follow $n$.

With all external legs allowed to be off-shell, we have
\begin{equation}
    T_{(Q\cup R)\setminus\{i,j\}}
    T_{ij}
    \left(
        Z_{Q\mu}{}^{\bar\nu}
        X_R^{\mu\bar\mu}
    \right)
    =
    \bar Z_Q^{\bar\nu}
    \bar X_R^{\bar\mu}.
\label{eq:NLSM_X_adjacent}
\end{equation}

In particular, for a root leg $n$ in a $Z$ state, taking $Q=\{n\}$ and $R=P$ gives
\begin{equation}
    \mathcal T[Pn]
    \left(
        X_P^{\mu\bar\mu}
        Z_{n\mu\bar\mu}
    \right)
    =
    \bar X_P\cdot\bar Z_n.
\label{eq:BI_NLSM_X}
\end{equation}

Equation~\eqref{eq:NLSM_X_adjacent} can be proved by induction on the length of $R$. We substitute the BI $X$-current recursion~\eqref{eq:BI_X_rec} into the left-hand side and eliminate the quartic-vertex contributions. We then consider separately the cases in which the two $Y$ legs belong to the same subcurrent or to different subcurrents.

When both $Y$ legs belong to the shorter $X$ current $X_T$, eq.~\eqref{eq:NLSM_Z_general} requires $S$ to be a contiguous subword in the terms containing $Z_SX_T$. Applying the insertion operators to the contractions of the various momenta with the $Z$ currents shows that a nonzero contribution is possible only when $S$ is at the left or right end of $R$, corresponding to $R=ST$ and $R=TS$, respectively. In the two cases we apply the induction hypothesis to the contractions of $Z_S$ with $X_T$ and of $Z_Q$ with $X_T$, respectively.

When the two $Y$ legs belong to $Y_S$ and $Y_T$, respectively, the trace operator extracts the coefficient of $\epsilon_i\cdot\epsilon_j$ in the contraction of the two $Y$ currents. The insertion operators further require $S,T$ to be contiguous subwords satisfying $R=ST$, with $i\in S$ and $j\in T$. Using eq.~\eqref{eq:lem8}, these terms give the contributions containing $\bar Y_S\bar Y_T$ in the NLSM recursion. For $R=i(i+1)\cdots j$, both ends are $Y$ legs and only this type of term can contribute, giving the base case of the induction.

The sum of these contributions agrees with the NLSM recursion relation~\eqref{eq:NLSM_X_rec} for the $X$ current.
Equations~\eqref{eq:lem8} and~\eqref{eq:NLSM_X_adjacent} also hold for any insertion order that yields the same color ordering.
Appendix~\ref{app:nlsm_x} gives the full induction proof of eq.~\eqref{eq:NLSM_X_adjacent} and discusses the equivalence of these insertion orders.

\subsection{Current relations between BI and the special Galileon}
\label{sec:BI_SG}
\label{subsec:compare_x}

We now consider the action of the trace and longitudinal operators on BI multiparticle currents. We use the SG recursion relations in eqs.~\eqref{eq:SG_X_rec}--\eqref{eq:SG_Z_rec}, with the external $Z$ legs on shell and the two $Y$ legs allowed to be off shell. The subsequent proof uses these recursions algebraically without reimposing the on-shell conditions.

\paragraph{\texorpdfstring{$Z$-current relation.}{Z-current relation}}

\noindent\textbf{Lemma.}\enspace{}Let $M\subseteq A\subseteq N$ be sets of external-leg labels, with $M$ nonempty and every leg in $M$ a $Z$ state. The longitudinal operator satisfies
\begin{equation}
    \mathcal L_M^N
    \left(k_{A,\mu}Z_M^{\mu\bar\nu}\right)
    =
    k_{A\setminus M,\mu}\hat Z_M^{\mu\bar\nu}.
    \label{eq:BI_SG_Z}
\end{equation}

In particular, when $A=M$,
\begin{equation*}
    \mathcal L_M^N
    \left(k_{M,\mu}Z_M^{\mu\bar\nu}\right)=0.
\end{equation*}

Equation~\eqref{eq:BI_SG_Z} can be proved by induction on $|M|$. For $M=\{a\}$, the result follows directly from the single-particle boundary conditions and the definition of the longitudinal operator.

For $|M|>1$, we substitute the BI $Z$-current recursion~\eqref{eq:BI_Z_rec} into the left-hand side of eq.~\eqref{eq:BI_SG_Z}. The quartic-vertex contributions and the terms in which two $Z$ subcurrents are contracted directly in the first set of Lorentz indices contain polarization inner products and vanish under the action of the longitudinal operator.

For the remaining ordered partitions $M=Q\sqcup R$, the induction hypothesis gives
\begin{equation*}
\begin{aligned}
\mathcal L_Q^N
\left((k_Q+2k_R)_\rho Z_Q^{\rho\bar\sigma}\right)
=2k_{R,\rho}\hat Z_Q^{\rho\bar\sigma},\quad
\mathcal L_R^N
\left(k_{A,\mu}Z_R^{\mu\bar\nu}\right)
=k_{A\setminus R,\mu}\hat Z_R^{\mu\bar\nu}.
\end{aligned}
\end{equation*}

Using
$k_{A\setminus R}=k_{A\setminus M}+k_Q$
and exchanging $Q$ and $R$ in the sum, we find that the terms containing $k_Q$ cancel. The remaining terms give eq.~\eqref{eq:BI_SG_Z} upon application of the SG $Z$-current recursion~\eqref{eq:SG_Z_rec}. The full proof is given in appendix~\ref{app:sg_z}.

\paragraph{\texorpdfstring{$Y$-current relation.}{Y-current relation}}

Let $M,N$ be disjoint sets of external-leg labels containing the $Y$ legs $i\in M$ and $j\in N$, respectively, with all other external legs in $Z$ states. We write $W=M\cup N$.
\begin{equation}
    \mathcal L_{W\setminus\{i,j\}}^W
    T_{ij}
    \left(Y_M\cdot Y_N\right)
    =
    \hat Y_M\hat Y_N.
\label{eq:BI_SG_Y_product}
\end{equation}

In particular, for a root leg $n$ in a $Y$ state, setting $M=P$, $N=\{n\}$, and $j=n$ and using $\hat Y_n=1$ gives
\begin{equation}
    \mathcal L_{P\setminus\{i\}}^{P\cup\{n\}}
    T_{in}
    \left(Y_P\cdot Y_n\right)
    =
    \hat Y_P.
\label{eq:BI_SG_Y_root}
\end{equation}

We prove eq.~\eqref{eq:BI_SG_Y_product} by induction on $|M|+|N|$. For $M=\{i\}$ and $N=\{j\}$, we have
\[
    T_{ij}(Y_i\cdot Y_j)
    =
    T_{ij}(\epsilon_i\cdot\epsilon_j)
    =
    1
    =
    \hat Y_i\hat Y_j.
\]

If $|M|+|N|>2$, at least one of the $Y$ currents contains more than one external leg. Without loss of generality, take $|M|>1$ and expand $Y_M$ in $Y_M\cdot Y_N$ using eq.~\eqref{eq:BI_Y_rec}. As in the BI--NLSM $Y$-current relation, after applying the trace operator and eliminating the quartic-vertex contributions, we need only the $Z_S(Y_T\cdot Y_N)$ terms in partitions $M=S\sqcup T$ satisfying $i\in T$.

We apply eq.~\eqref{eq:BI_SG_Z} to the pure $Z$ subcurrent. Since $M=S\sqcup T$, we have
\begin{equation*}
\begin{aligned}
\mathcal L_S^W
\left(k_{M,\rho}Z_S^{\rho\bar\mu}\right)
=k_{T,\rho}\hat Z_S^{\rho\bar\mu},\quad
\mathcal L_S^W
\left(k_{S,\rho}Z_S^{\rho\bar\mu}\right)
=0.
\end{aligned}
\end{equation*}
Linearity then also gives
\[
\mathcal L_S^W
\left(k_{T,\rho}Z_S^{\rho\bar\mu}\right)
=
k_{T,\rho}\hat Z_S^{\rho\bar\mu}.
\]
Applying the induction hypothesis to $Y_T\cdot Y_N$ gives
\begin{equation}
\begin{aligned}
    &\mathcal L_{W\setminus\{i,j\}}^W
    T_{ij}
    \left(Y_M\cdot Y_N\right)=
    \frac{\hat Y_N}{2\sqrt{2}k_M^2}
    \sum_{\substack{M=S\sqcup T\\i\in T}}
    k_{T\rho}(k_T+k_M)_{\bar\mu}
    \hat Z_S^{\rho\bar\mu}\hat Y_T=\hat Y_M\hat Y_N,
\end{aligned}
\label{eq:SG_Y_projected}
\end{equation}
The last equality follows from the SG recursion relation~\eqref{eq:SG_Y_rec} for the $Y$ current.

The longitudinal operators impose no particular ordering on the external-leg labels of the subcurrents, in contrast to the ordering in eq.~\eqref{eq:NLSM_Y_projected}. Equation~\eqref{eq:SG_Y_projected} therefore retains the sum over $M=S\sqcup T$ in the BI recursion.

\paragraph{\texorpdfstring{$X$-current relation.}{X-current relation}}

For the $X$ current, applying the trace and longitudinal operators to the BI current contraction yields the corresponding SG contraction plus an additional term proportional to the total momentum of the $X$ current.

Let $Q,R$ be disjoint sets of external-leg labels, with both $Y$ legs $i,j$ in $R$ and all other external legs in $Z$ states. We write $W=Q\cup R$.
\begin{equation}
\begin{aligned}
\mathcal L_{W\setminus\{i,j\}}^W
\mathcal T_{ij}
\left(
Z_Q^{\rho\bar\sigma}
X_{R,\rho}{}^{\bar\nu}
\right)=
\hat Z_Q^{\rho\bar\sigma}
\hat X_{R,\rho}{}^{\bar\nu}
+
\frac{k_{R,\rho}\hat Z_Q^{\rho\bar\sigma}}
{k_R^2}\Gamma_R^{\bar\nu}.
\end{aligned}
\label{eq:lem14}
\end{equation}
Here $\Gamma_R^{\bar\nu}$ depends only on the external legs in $R$. For any external-leg label set $P$ containing two $Y$ legs, $\Gamma_P^{\bar\nu}$ satisfies the recursion relation
\begin{equation}
\begin{aligned}
    \Gamma_P^{\bar\nu}
    ={}&
    -\frac{1}{2\sqrt{2}}
    \sum_{\substack{P=A\sqcup B\\i,j\in B}}
    \hat Z_A^{\rho\bar\sigma}
    \Bigg[
        k_B^{\bar\nu}
        \hat X_{B\rho\bar\sigma}
        -
        k_{B\bar\sigma}
        \hat X_{B\rho}{}^{\bar\nu}
        +
        \frac{k_{B\rho}}{k_B^2}
        \left(
            k_B^{\bar\nu}\Gamma_{B\bar\sigma}
            -
            k_{B\bar\sigma}\Gamma_B^{\bar\nu}
        \right)
    \Bigg]\\
    &-
    \frac{k_P^{\bar\nu}}{8\sqrt{2}}
    \sum_{\substack{P=A\sqcup B\\
                    i,j\text{, one per }A,B}}
    \hat Y_A\hat Y_B.
\end{aligned}
\label{eq:Gamma_SG_rec}
\end{equation}

In particular, for a root leg $n$ in a $Z$ state, taking $Q=\{n\}$ and $R=P$ gives
\begin{equation}
\begin{aligned}
\mathcal L_{(P\cup\{n\})\setminus\{i,j\}}^{P\cup\{n\}}
\mathcal T_{ij}
\left(
Z_n^{\rho\bar\sigma}X_{P,\rho\bar\sigma}
\right)=
\hat Z_n^{\rho\bar\sigma}
\hat X_{P,\rho\bar\sigma}
+
\frac{k_{P,\rho}\hat Z_n^{\rho\bar\sigma}}
{k_P^2}\Gamma_{P,\bar\sigma}.
\end{aligned}
\label{eq:BI_SG_X_root}
\end{equation}

To identify the origin of the difference term in eq.~\eqref{eq:lem14}, first consider $R=\{i,j\}$. After the trace operator $T_{ij}$ acts on the BI $X$-current recursion, only terms containing $Y_S\cdot Y_T$ can contribute. Using eq.~\eqref{eq:BI_SG_Y_product} and comparing with the SG $X$-current recursion, we obtain the following difference between the coefficients of $\hat Y_S\hat Y_T$ in the two theories:
\[
\begin{aligned}
    -\frac{k_S^\mu k_T^{\bar\mu}}
          {2\sqrt{2}k_R^2}
    +
    \frac{(k_S^\mu-k_T^\mu)k_T^{\bar\mu}}
         {4\sqrt{2}k_R^2}
    =
    -\frac{k_R^\mu k_T^{\bar\mu}}
          {4\sqrt{2}k_R^2}.
\end{aligned}
\]

Since $\hat Y_S\hat Y_T$ is invariant under exchange of $S,T$, we can replace $k_T^{\bar\mu}$ by $k_R^{\bar\mu}/2$ inside the sum. This gives
\[
\begin{aligned}
    \mathcal L_{W\setminus\{i,j\}}^W
    T_{ij}
    \left(
        Z_{Q\mu}{}^{\bar\nu}
        X_R^{\mu\bar\mu}
    \right)
    -
    \hat Z_{Q\mu}{}^{\bar\nu}
    \hat X_R^{\mu\bar\mu}=
    -\frac{
        k_{R\mu}\hat Z_Q^{\mu\bar\nu}
    }{k_R^2}
    \frac{k_R^{\bar\mu}}{8\sqrt{2}}
    \sum_{R=S\sqcup T}
    \hat Y_S\hat Y_T.
\end{aligned}
\]
This agrees with eq.~\eqref{eq:Gamma_SG_rec} for $R=\{i,j\}$.

When $R$ contains more external legs, we must consider the contraction of $Z_S$ with $X_T$ in addition to the contraction of two $Y$ currents. We apply eq.~\eqref{eq:BI_SG_Z} to the pure $Z$ subcurrent and the induction hypothesis to the $X_T$ subcurrent containing the two $Y$ legs. We then compare the transmuted BI recursion terms with the SG $X$-current recursion~\eqref{eq:SG_X_rec}. Using $k_S-k_T=k_R-2k_T$, the four $\hat Z_S\hat X_T$ terms without an explicit factor of $k_R^\mu$ agree term by term with the SG $X$-current recursion. The terms involving $\Gamma_T$ from the induction hypothesis and the remaining contributions from the two $Y$ currents are all proportional to $k_R^\mu$. Combining them gives precisely the recursion relation~\eqref{eq:Gamma_SG_rec} previously defined for $\Gamma_R$. Appendix~\ref{app:sg_x} gives the full calculation.

To extract the on-shell amplitude, we first multiply by $k_P^2$ to remove the root propagator and then impose total momentum conservation $k_P=-k_n$. The single-particle current $\hat Z_n^{\mu\bar\nu}=k_n^\mu k_n^{\bar\nu}$ of the SG root leg and its on-shell condition $k_n^2=0$ give
\[
k_{P\rho}\hat Z_n^{\rho\bar\sigma}
=-k_{n\rho}\hat Z_n^{\rho\bar\sigma}
=0.
\]
Thus the difference term in eq.~\eqref{eq:BI_SG_X_root} does not contribute to the on-shell amplitude. Comparing with eq.~\eqref{eq:BI_NLSM_X}, the off-shell BI--SG $X$-current relation contains the difference term specified by eq.~\eqref{eq:Gamma_SG_rec}, whereas the BI--NLSM $X$-current relation has no such term.

\subsection{Four-point examples}
\label{subsec:examples}

We test the multiparticle-current relations above with four-point calculations. We apply the transmutation operators to the BI multiparticle-current contractions and compare the results with those from the NLSM and SG recursion relations.

\paragraph{Y current.}

Take the external states $(Z_1,Y_2,Z_3,Y_4)$. The NLSM recursion relation~\eqref{eq:NLSM_Y_rec} gives
\[
\bar Y_{12}
=-\frac{k_1\cdot k_2+k_1^2/2}
{\sqrt{2}\,k_{12}^2},
\qquad
\bar Y_{23}
=\frac{k_2\cdot k_3+k_3^2/2}
{\sqrt{2}\,k_{23}^2}.
\]
The SG recursion relation~\eqref{eq:SG_Y_rec} gives
\[
\hat Y_{12}
=\frac{(k_1\cdot k_2)
(k_1\cdot k_2+k_1^2/2)}
{\sqrt{2}\,k_{12}^2},
\qquad
\hat Y_{23}
=\frac{(k_2\cdot k_3)
(k_2\cdot k_3+k_3^2/2)}
{\sqrt{2}\,k_{23}^2}.
\]
In addition, eq.~\eqref{eq:SG_Z_rec} gives
\[
\hat Z_{13}^{\mu\bar\nu}
=
\frac{(k_1\cdot k_3)(k_1-k_3)^\mu}
{\sqrt{2}\,k_{13}^2}
\left[
(k_{13}\cdot k_3)k_1^{\bar\nu}
-(k_{13}\cdot k_1)k_3^{\bar\nu}
\right].
\]
We substitute these currents into the respective NLSM and SG recursions for $Y_{123}$ and compare the results with those obtained by applying the operators to the BI contraction:

\begin{align}
 &\mathcal T_{4,1,2}\mathcal T_{2,3,4}T_{24}
    (Y_{123}\cdot Y_4)=\bar Y_{123}\nonumber\\
 &\quad=-\frac{1}{2k_{123}^2}
 \left[
 \frac{(k_1\cdot k_2+k_1^2/2)(k_3\cdot k_{12}+k_3^2/2)}{k_{12}^2}
 +\frac{(k_3\cdot k_2+k_3^2/2)(k_1\cdot k_{23}+k_1^2/2)}{k_{23}^2}
 \right],\nonumber\\[4pt]
 &\mathcal L_1^{\{1,2,3,4\}}\mathcal L_3^{\{1,2,3,4\}}T_{24}
    (Y_{123}\cdot Y_4)=\hat Y_{123}\nonumber\\
 &\quad=\frac{1}{2k_{123}^2}
 \left[
 \frac{(k_1\cdot k_2)(k_3\cdot k_{12})
       (k_1\cdot k_2+k_1^2/2)(k_3\cdot k_{12}+k_3^2/2)}{k_{12}^2}
 \right.\nonumber\\
 &\qquad
 +\frac{(k_3\cdot k_2)(k_1\cdot k_{23})
       (k_3\cdot k_2+k_3^2/2)(k_1\cdot k_{23}+k_1^2/2)}{k_{23}^2}
 \nonumber\\
 &\qquad\left.
 +\frac{(k_1\cdot k_3)[(k_1-k_3)\cdot k_2]
       \big[(k_{13}\cdot k_3)(k_1\cdot k_2)-
            (k_{13}\cdot k_1)(k_3\cdot k_2)\big]}{k_{13}^2}
 \right].
 \label{eq:ex_Y123_results}
\end{align}

The insertion operators thus eliminate recursion terms incompatible with the given color ordering, while the longitudinal operators retain the contribution from $Z_{13}Y_2$. The two results agree with the NLSM and SG BG recursion relations, respectively, verifying the corresponding $Y$-current relations.

\paragraph{X current.}

We take the external states $(Y_1,Z_2,Y_3,Z_4)$ and compute $X_{123}\cdot Z_4$. The BI recursion relation~\eqref{eq:BI_X_rec} gives
\begin{equation}
\mathcal T_{13}X_{13}^{\mu\bar\nu}
=-\frac{k_1^\mu k_3^{\bar\nu}
+k_3^\mu k_1^{\bar\nu}}
{2\sqrt{2}\,k_{13}^2}.
\end{equation}

For the BI--NLSM relation, the full operator
$\mathcal T[1234]
=\mathcal T_{1,2,3}\mathcal T_{3,4,1}\mathcal T_{13}$
acts on the BI current contraction as follows:
\begin{equation}
\begin{aligned}
&\mathcal T[1234](X_{123}\cdot Z_4)\\
&=\frac{1}{4k_{123}^2}
\left[
\frac{(k_1\cdot k_2+k_2^2/2)
[k_4\cdot(k_3-k_{12})]}{k_{12}^2}
+\frac{(k_2\cdot k_3+k_2^2/2)
[k_4\cdot(k_1-k_{23})]}{k_{23}^2}
\right].
\end{aligned}
\end{equation}
The NLSM recursion relation~\eqref{eq:NLSM_Y_rec} gives
\[
\bar Y_{12}
=\frac{k_1\cdot k_2+k_2^2/2}
{\sqrt{2}\,k_{12}^2},
\qquad
\bar Y_{23}
=-\frac{k_2\cdot k_3+k_2^2/2}
{\sqrt{2}\,k_{23}^2}.
\]
Substituting into eq.~\eqref{eq:NLSM_X_rec} and contracting with $\bar Z_4=k_4$ gives
\begin{equation}
\begin{aligned}
&\bar X_{123}\cdot\bar Z_4\\
&=\frac{1}{4k_{123}^2}
\left[
\frac{(k_1\cdot k_2+k_2^2/2)
[k_4\cdot(k_3-k_{12})]}{k_{12}^2}
+\frac{(k_2\cdot k_3+k_2^2/2)
[k_4\cdot(k_1-k_{23})]}{k_{23}^2}
\right].
\end{aligned}
\end{equation}
The two sides agree, verifying the BI--NLSM $X$-current relation without imposing on-shell conditions on the external legs.

For the BI--SG relation, we keep the external $Z$ legs on shell and use the recursion relations in eqs.~\eqref{eq:SG_X_rec}--\eqref{eq:SG_Z_rec}. In this calculation, we do not use the on-shell conditions again.

We first compute the SG side. From eqs.~\eqref{eq:SG_X_rec}--\eqref{eq:SG_Y_rec} and the single-particle boundary conditions, we obtain
\[
\hat X_{13}^{\mu\bar\nu}
=\frac{(k_1-k_3)^\mu(k_1-k_3)^{\bar\nu}}
{4\sqrt{2}\,k_{13}^2},
\]
and
\[
\hat Y_{12}
=\frac{(k_1\cdot k_2)
(k_1\cdot k_2+k_2^2/2)}
{\sqrt2\,k_{12}^2},
\qquad
\hat Y_{23}
=\frac{(k_2\cdot k_3)
(k_2\cdot k_3+k_2^2/2)}
{\sqrt2\,k_{23}^2}.
\]
We substitute these results into the SG $X$-current recursion~\eqref{eq:SG_X_rec}. The $\hat Z_2\hat X_{13}$ term, when contracted with the root leg
$\hat Z_4^{\mu\bar\nu}=k_4^\mu k_4^{\bar\nu}$
gives
\[
\frac{
\big[
(k_2\cdot k_3)(k_4\cdot k_1)
-(k_1\cdot k_2)(k_4\cdot k_3)
\big]^2
}{2k_{123}^2k_{13}^2}.
\]
The other two terms come from the two $Y$ subcurrents. Combining the terms gives
\begin{equation}
\begin{aligned}
\hat X_{123}\cdot\hat Z_4
={}&\frac{
\left[
(k_{13}\cdot k_4)(k_2\cdot(k_1-k_3))
-(k_{13}\cdot k_2)(k_4\cdot(k_1-k_3))
\right]^2
}{8k_{123}^2k_{13}^2}\\
&+\frac{
(k_1\cdot k_2)(k_1\cdot k_2+k_2^2/2)
[k_4\cdot(k_{12}-k_3)]^2
}{8k_{123}^2k_{12}^2}\\
&+\frac{
(k_2\cdot k_3)(k_2\cdot k_3+k_2^2/2)
[k_4\cdot(k_1-k_{23})]^2
}{8k_{123}^2k_{23}^2}.
\end{aligned}
\end{equation}

We then compute the BI side. Following the definition of the longitudinal operator in eq.~\eqref{eq:long_op_def}, we differentiate the BI expression after applying the trace operator. In particular,
\[
\mathcal L_2^{\{1,2,3,4\}}(\epsilon_2\cdot k_2)=0,
\qquad
\mathcal L_2^{\{1,2,3,4\}}
[\epsilon_2\cdot(k_2+2k_{13})]
=2k_2\cdot k_{13}.
\]
Using the previously computed
$\mathcal T_{13}X_{13}^{\mu\bar\nu}$
and combining the terms gives
\begin{equation}
\begin{aligned}
&\mathcal L_2^{\{1,2,3,4\}}
\mathcal L_4^{\{1,2,3,4\}}
\mathcal T_{13}(X_{123}\cdot Z_4)\\
&=-\frac{
\left[
(k_{13}\cdot k_4)(k_2\cdot(k_1-k_3))
-(k_{13}\cdot k_2)(k_4\cdot(k_1-k_3))
\right]
}{16k_{123}^2k_{13}^2}\\
&\quad\times
\Big[
(k_4\cdot(k_2-k_{13}))(k_2\cdot(k_1-k_3))
+2(k_2\cdot k_{13})(k_4\cdot(k_1-k_3))
\Big]\\
&\quad-\frac{
(k_1\cdot k_2)(k_1\cdot k_2+k_2^2/2)
(k_4\cdot k_{12})(k_4\cdot k_3)
}{2k_{123}^2k_{12}^2}\\
&\quad-\frac{
(k_2\cdot k_3)(k_2\cdot k_3+k_2^2/2)
(k_4\cdot k_1)(k_4\cdot k_{23})
}{2k_{123}^2k_{23}^2}.
\end{aligned}
\end{equation}

Subtracting eq.~(3.21) from eq.~(3.22) gives

\begin{equation}
\begin{aligned}
\mathcal L_2^{\{1,2,3,4\}}
\mathcal L_4^{\{1,2,3,4\}}
\mathcal T_{13}
(X_{123}\cdot Z_4)
-\hat X_{123}\cdot\hat Z_4=
\frac{k_{123}\cdot k_4}{k_{123}^2}
k_{4,\bar\nu}\Gamma_{123}^{\bar\nu}.
\end{aligned}
\end{equation}

The recursion relation~\eqref{eq:Gamma_SG_rec} gives the difference term directly:
\begin{equation}
\begin{aligned}
\Gamma_{123}^{\bar\nu}
={}&\frac{k_2\cdot(k_1-k_3)}{8k_{13}^2}
\left[
(k_2\cdot k_3)k_1^{\bar\nu}
-(k_1\cdot k_2)k_3^{\bar\nu}
\right]\\
&-\frac{k_{123}^{\bar\nu}}8
\left[
\frac{(k_1\cdot k_2)(k_1\cdot k_2+k_2^2/2)}
{k_{12}^2}
+\frac{(k_2\cdot k_3)(k_2\cdot k_3+k_2^2/2)}
{k_{23}^2}
\right].
\end{aligned}
\end{equation}

This verifies the BI--SG $X$-current relation in this example. The full difference between the two sides is the displayed contraction involving $\Gamma_{123}^{\bar\nu}$ and its momentum prefactor. When extracting the on-shell amplitude, we remove the root propagator and impose total momentum conservation and the on-shell condition on the root leg. The difference then gives no contribution to the amplitude.

\section{Unifying relations between one-loop integrands}
\label{sec:oneloop}

In the preceding section we established tree-level multiparticle-current relations between BI and NLSM and between BI and SG. Both $Y$-current relations allow the two external $Y$ legs to be off-shell. Sewing these two $Y$ legs therefore extends the tree-level current relations to one loop.

This section concerns $Y$-loop diagrams in the $XYZ$ representation. We first derive the one-loop transmutation operators from the tree-level $Y$-current relations and then illustrate the resulting diagram-by-diagram relations with explicit four-point Feynman-diagram calculations.

\noindent\textbf{One-loop transmutation operators.}
\label{subsec:loop_operators}

Let $P$ be the set of external-leg labels of the one-loop diagram. Consider a tree diagram with two additional $Y$ legs $i,j$. Choose $j$ as the root leg and write $W=P\cup\{i\}$. The corresponding tree-level current contraction is $Y_W\cdot Y_j$. Sewing the two $Y$ legs gives the corresponding one-loop Feynman diagram.

Following the off-shell sewing prescription~\cite{Gomez:2022dzk,Chen:2023bji,Guo:2026ym}, we first multiply both sides of the off-shell tree-level relation by $k_W^2$ to remove the root propagator and then set $k_i=l$ and $k_j=-l$.

For BI theory, we denote the operation of sewing the two $Y$ legs by $\mathcal S$, which acts as
\begin{equation}
    \epsilon_i^\mu \epsilon_j^\nu \mapsto \frac{\eta^{\mu\nu}}{l^2} \,.
    \label{eq:sewing_rule}
\end{equation}

For NLSM and SG, $Y$ is a scalar field, and the corresponding sewing operation $\mathcal S_{\mathrm{sc}}$ introduces only the scalar propagator $1/l^2$.

If the polarization vectors of the two $Y$ legs contract directly in a BI tree-level expression, sewing gives
\[
\epsilon_i\cdot\epsilon_j
\longmapsto
\frac{\eta^{\mu\nu}\eta_{\mu\nu}}{l^2}
=\frac{d}{l^2},
\]
where $d$ is the spacetime dimension. If the two polarization vectors instead contract with other vectors, sewing gives the corresponding inner product without an explicit dimension factor.

We therefore treat the explicit factor $d$ from contracting the Lorentz indices as an independent variable and define
\begin{equation}
    D := \frac{\partial}{\partial d} \,, \qquad
    \partial_{al} := \frac{\partial}{\partial(\epsilon_a\cdot l)} \,, \qquad
    \partial_{ab} := \frac{\partial}{\partial(\epsilon_a\cdot k_b)} \,.
    \label{eq:oneloop_partials}
\end{equation}

For a tree-level expression with the root propagator removed, these sewing rules give
\[
D\mathcal S
=\mathcal S_{\mathrm{sc}}T_{ij}.
\]
Differentiating with respect to the explicit dimension factor after sewing is thus equivalent to applying the trace operator to the two $Y$ legs before sewing. The corresponding derivative with respect to the spacetime dimension was also obtained in ref.~\cite{Zhou:2021kzv} using a forward-limit construction.

First consider the unifying relation between BI and NLSM. Let $(i,a_1,\ldots,a_m,j)$ be the color ordering before sewing. We write $\sigma=(a_1,\ldots,a_m)$ and $W=\{i,a_1,\ldots,a_m\}$ and set $a_0=i$. The off-shell $Y$-current relation in section~3, eq.~\eqref{eq:BI_NLSM_Y}, gives
\begin{equation*}
\left(
\prod_{r=1}^{m}
\mathcal T_{a_{r-1},a_r,j}
\right)
T_{ij}(Y_W\cdot Y_j)
=
\bar Y_{i\sigma}.
\end{equation*}

The independent root-leg momentum $k_j$ does not appear in $Y_W\cdot Y_j$, so the derivatives with respect to $\epsilon_{a_r}\cdot k_j$ in the insertion operators give zero. We apply the tree-level insertion operators first. We then sew the two $Y$ legs with $k_i=l$ and $k_j=-l$. This gives the following correspondence term by term:
\begin{equation*}
\mathcal T_{i,a_1,j}
\longrightarrow
\partial_{a_1l},
\qquad
\mathcal T_{a_{r-1},a_r,j}
\longrightarrow
\partial_{a_ra_{r-1}},
\quad 2\leq r\leq m.
\end{equation*}

Using the relation $D\mathcal S=\mathcal S_{\mathrm{sc}}T_{ij}$ obtained above, we define the BI-to-NLSM one-loop insertion operator by
\begin{equation}
\mathcal R_l[\sigma]
:=
\partial_{a_1l}
\prod_{r=2}^{m}\partial_{a_ra_{r-1}}.
\label{eq:Rl_def}
\end{equation}

The unifying relation between BI and NLSM after sewing is
\[
\mathcal R_l[\sigma]D\,\mathcal S\!\left(k_W^2 Y_W\cdot Y_j\right)
=\mathcal S_{\rm sc}\!\left(k_W^2\bar Y_{i\sigma}\right).
\]

\phantomsection
\label{subsec:loop_counting}

The insertion operator in eq.~\eqref{eq:Rl_def} depends on the ordered list $\sigma=(a_1,\ldots,a_m)$. Because one-loop color-ordered amplitudes are cyclically symmetric, we sum over all cyclic permutations of $\sigma$. We denote the set of these permutations by $\operatorname{cyc}(\sigma)$ and use $\bar{\sigma}$ to refer to the same color ordering modulo cyclic permutations. The corresponding one-loop transmutation operator is
\begin{equation}
    \mathcal O_N[\bar{\sigma}] := \sum_{\mathmakebox[3em][c]{\rho\in\operatorname{cyc}(\sigma)}} \mathcal R_l[\rho]\, D \,.
    \label{eq:ON_def}
\end{equation}
This is analogous to the one-loop transmutation operator obtained in the CHY representation~\cite{Zhou:2021kzv}. As discussed in section~\ref{sec:BI_NLSM}, the tree-level transmutation
operator for a given color ordering is not unique.
For example, applying the above procedure to the
tree-level transmutation operator obtained by inserting
the legs in the order $a_m,\ldots,a_1$ gives the
one-loop insertion operator
\begin{equation*}
\widetilde{\mathcal R}_l[\sigma]
=
\left[
\prod_{r=1}^{m-1}
(\partial_{a_rl}-\partial_{a_ra_{r+1}})
\right]
\partial_{a_ml}.
\end{equation*}

We next consider the unifying relation between BI and SG. After the trace operator $T_{ij}$ acts, the tree-level expression is independent of both the polarization vector $\epsilon_j$ and the momentum $k_j$ of the root leg $j$, so differentiation with respect to $\epsilon_a\cdot k_j$ in the tree-level longitudinal operators gives zero. After sewing, terms involving $k_i$ become terms involving the loop momentum $l$. The corresponding longitudinal operator is
\begin{equation}
    \mathcal L_a^{l;P} := (k_a\cdot l)\partial_{al} + \sum_{\substack{b\in P \\ b\neq a}} (k_a\cdot k_b)\partial_{ab} \,.
    \label{eq:La_loop}
\end{equation}

Equation~\eqref{eq:BI_SG_Y_root} then gives the BI-to-SG one-loop transmutation operator
\begin{equation}
    O_S := \left( \prod_{a\in P} \mathcal L_a^{l;P} \right) D \,.
    \label{eq:OS_def}
\end{equation}

The unifying relation between BI and SG after sewing is
\[
O_S\,\mathcal S\!\left(k_W^2 Y_W\cdot Y_j\right)
=\mathcal S_{\rm sc}\!\left(k_W^2\hat Y_W\right).
\]

Sewing the two $Y$ legs carries the off-shell diagram-by-diagram tree-level relations established in section~3 over to the corresponding one-loop Feynman diagrams. The operator replacement above leaves the propagator structure intact, so the diagram-by-diagram correspondence holds with the same loop-momentum routing on both sides.

\noindent\textbf{Four-point examples.}
\label{subsec:loop_examples}
\label{subsec:loop_trace}

We illustrate the one-loop unifying relations derived above with four-point Feynman diagrams. For each diagram, we compute the corresponding tree diagram using Berends--Giele recursion for multiparticle currents, remove the root propagator, and sew the two off-shell $Y$ legs to obtain the integrand.

The derivative $D$ extracts the coefficient of the explicit spacetime-dimension factor generated by the closed Lorentz-index contraction in the sewing step. We then apply the one-loop insertion and longitudinal operators separately and compare with the corresponding NLSM and SG integrands.

In the figures below, solid lines with arrows denote $Y$ propagators, and dashed lines denote external $Z$ legs or internal mixed $XZ$ propagators. The left panel of each figure shows the tree diagram before sewing, and the right panel shows the one-loop diagram obtained by sewing the two $Y$ legs. The dashed arc below the tree diagram illustrates
the operation of sewing the two off-shell $Y$ legs
and does not represent an additional propagator.
Since the Feynman diagrams on the two sides of the
transmutation relations have similar structures,
we show only the BI diagrams for illustration,
without separately drawing the corresponding
NLSM and SG diagrams.

\begin{figure}[!htbp]
\centering
\begin{minipage}[c]{0.44\linewidth}
\centering
\begin{tikzpicture}[scale=0.84, line width=0.9pt,
    >=Stealth,
    yline/.style={postaction={decorate}, decoration={markings, mark=at position 0.55 with {\arrow{>}}}},
    xzline/.style={dashed, postaction={decorate}, decoration={markings, mark=at position 0.55 with {\arrow{>}}}},
    sewing/.style={line width=0.45pt, dash pattern=on 4.8pt off 3.8pt}]
    \coordinate (yl) at (-3.18,0);
    \coordinate (yr) at (3.18,0);
    \coordinate (a0) at (-1.63,0);
    \coordinate (a1) at (0.815,0);
    \coordinate (a2) at (2.445,0);
    \coordinate (z1) at (-2.445,1.75);
    \coordinate (z2) at (-0.815,1.75);
    \coordinate (z3) at (0.815,1.75);
    \coordinate (z4) at (2.445,1.75);
    \draw[sewing] (yl) .. controls (-2.78,-1.36) and (2.78,-1.36) .. (yr);
    \draw[yline] (yl) node[left=2pt,inner sep=0pt] {$Y$} -- node[above,inner sep=2pt] {$l$} (a0);
    \draw[yline] (a0) -- node[below,inner sep=2pt] {$l+k_{12}$} (a1);
    \draw[yline] (a1) -- node[below,inner sep=2pt] {$l+k_{123}$} (a2);
    \draw[yline] (a2) -- node[above,inner sep=2pt] {$-l$} (yr) node[right=2pt,inner sep=0pt] {$Y$};
    \draw[dashed] (a0) -- (z1);
    \draw[dashed] (a0) -- (z2);
    \draw[dashed] (a1) -- (z3);
    \draw[dashed] (a2) -- (z4);
    \node[above] at (z1) {$Z_1$};
    \node[above] at (z2) {$Z_2$};
    \node[above] at (z3) {$Z_3$};
    \node[above] at (z4) {$Z_4$};
    \fill (a0) circle (2pt);
    \fill (a1) circle (2pt);
    \fill (a2) circle (2pt);
\end{tikzpicture}
\end{minipage}\begin{minipage}[c]{0.10\linewidth}
\centering
\(\Longrightarrow\)
\end{minipage}\begin{minipage}[c]{0.44\linewidth}
\centering
\begin{tikzpicture}[scale=0.84, line width=0.9pt,
    >=Stealth,
    yline/.style={postaction={decorate}, decoration={markings, mark=at position 0.55 with {\arrow{>}}}},
    xzline/.style={dashed, postaction={decorate}, decoration={markings, mark=at position 0.55 with {\arrow{>}}}}]
    \coordinate (top) at (0, 1.8);
    \coordinate (left) at (-1.6, -0.8);
    \coordinate (right) at (1.6, -0.8);
    \draw[yline] (left) -- node[left, xshift=-2pt] {$l$} (top);
    \draw[yline] (top) -- node[right, xshift=2pt] {$l+k_{12}$} (right);
    \draw[yline] (right) -- node[below] {$l+k_{123}$} (left);
    \node at (0, 0) {$Y$};
    \draw[dashed] (top) -- (-0.9, 2.9) node[above] {$Z_1$};
    \draw[dashed] (top) -- (0.9, 2.9) node[above] {$Z_2$};
    \draw[dashed] (right) -- (2.7, -1.4) node[right] {$Z_3$};
    \draw[dashed] (left) -- (-2.7, -1.4) node[left] {$Z_4$};
    \fill (top) circle (2pt);
    \fill (left) circle (2pt);
    \fill (right) circle (2pt);
\end{tikzpicture}
\end{minipage}
\caption{Left: tree diagram with a quartic $YYZZ$ vertex. Right: triangle diagram obtained by sewing the two off-shell $Y$ legs.}
\label{fig:four_pt_vertex}
\end{figure}
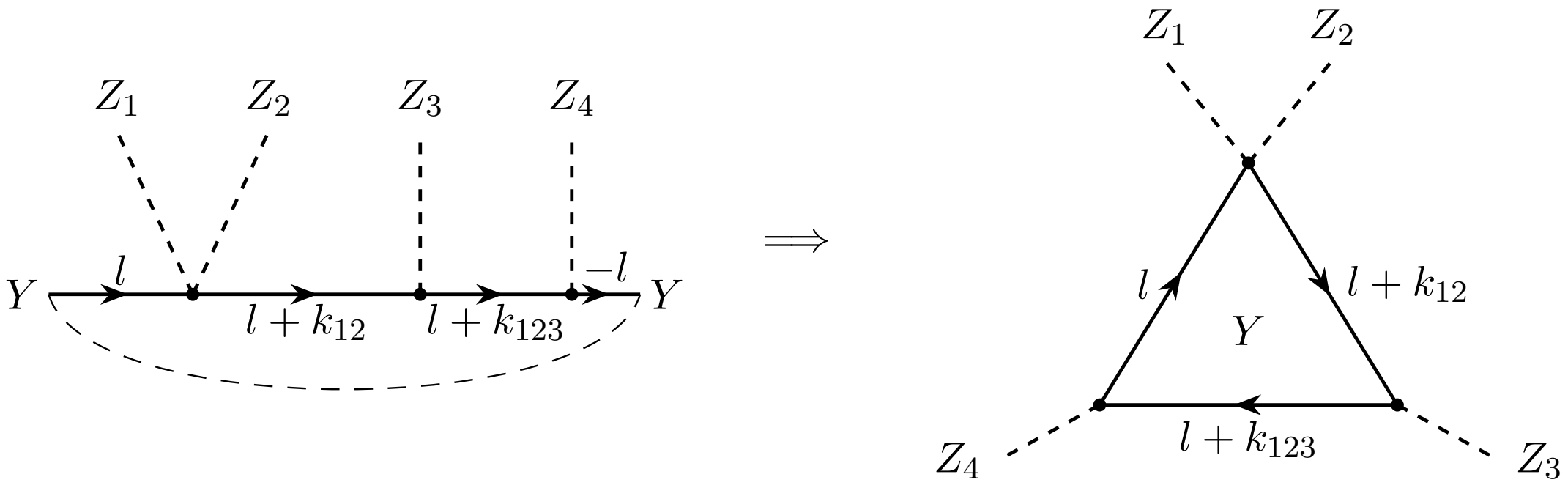
\FloatBarrier

We first consider the triangle with a quartic vertex in figure~\ref{fig:four_pt_vertex}. We compute the tree diagram from the corresponding quartic term in the BI $Y$-current recursion~\eqref{eq:BI_Y_rec} and sew the two $Y$ legs. The result of the dimension derivative still contains the factor $\epsilon_1\cdot\epsilon_2$. The remaining insertion or longitudinal derivatives annihilate this term:
\begin{equation}
 O_N[\overline{1234}]\,I_{\mathrm{BI}}=0,\qquad
 O_S\,I_{\mathrm{BI}}=0 .
 \label{eq:quartic_loop_vanish}
\end{equation}

We next consider a bubble diagram in which two cubic vertices attach to pure $Z$ subcurrents.

\FloatBarrier

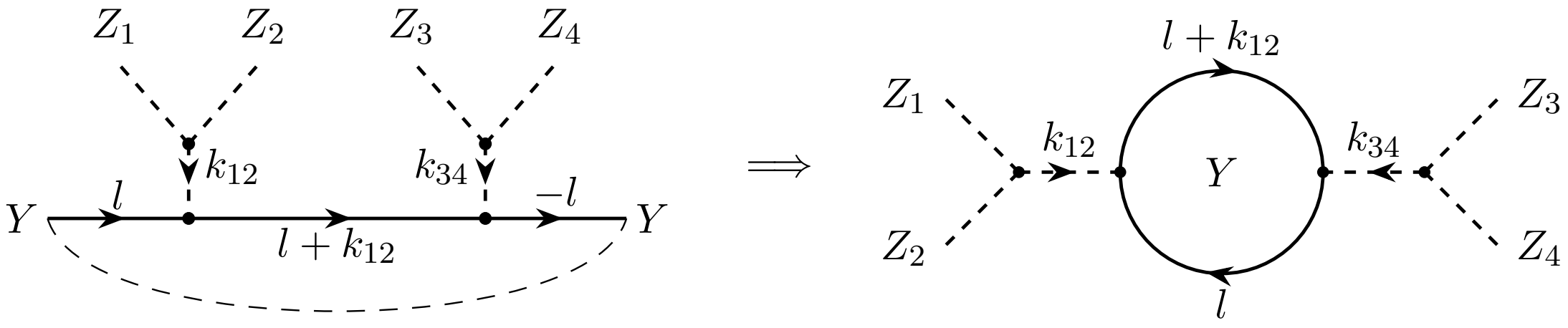
\begin{figure}[!htbp]
\centering
\begin{minipage}[c]{0.44\linewidth}
\centering
\begin{tikzpicture}[scale=0.84, line width=0.9pt,
    >=Stealth,
    yline/.style={postaction={decorate}, decoration={markings, mark=at position 0.55 with {\arrow{>}}}},
    xzline/.style={dashed, postaction={decorate}, decoration={markings, mark=at position 0.55 with {\arrow{>}}}},
    sewing/.style={line width=0.45pt, dash pattern=on 4.8pt off 3.8pt}]
    \coordinate (yl) at (-3.18,0);
    \coordinate (yr) at (3.18,0);
    \coordinate (a0) at (-1.63,0);
    \coordinate (a1) at (1.63,0);
    \coordinate (z1) at (-2.445,1.75);
    \coordinate (z2) at (-0.815,1.75);
    \coordinate (z3) at (0.815,1.75);
    \coordinate (z4) at (2.445,1.75);
    \draw[sewing] (yl) .. controls (-2.78,-1.36) and (2.78,-1.36) .. (yr);
    \draw[yline] (yl) node[left=2pt,inner sep=0pt] {$Y$} -- node[above,inner sep=2pt] {$l$} (a0);
    \draw[yline] (a0) -- node[below,inner sep=2pt] {$l+k_{12}$} (a1);
    \draw[yline] (a1) -- node[above,inner sep=2pt] {$-l$} (yr) node[right=2pt,inner sep=0pt] {$Y$};
    \coordinate (b0) at (-1.63,0.82);
    \draw[xzline] (b0) -- node[right,pos=0.30] {$k_{12}$} (a0);
    \draw[dashed] (b0) -- (z1);
    \draw[dashed] (b0) -- (z2);
    \coordinate (b1) at (1.63,0.82);
    \draw[xzline] (b1) -- node[left,pos=0.30] {$k_{34}$} (a1);
    \draw[dashed] (b1) -- (z3);
    \draw[dashed] (b1) -- (z4);
    \node[above] at (z1) {$Z_1$};
    \node[above] at (z2) {$Z_2$};
    \node[above] at (z3) {$Z_3$};
    \node[above] at (z4) {$Z_4$};
    \fill (a0) circle (2pt);
    \fill (a1) circle (2pt);
    \fill (b0) circle (2pt);
    \fill (b1) circle (2pt);
\end{tikzpicture}
\end{minipage}\begin{minipage}[c]{0.10\linewidth}
\centering
\(\Longrightarrow\)
\end{minipage}\begin{minipage}[c]{0.44\linewidth}
\centering
\begin{tikzpicture}[scale=0.78, line width=0.9pt,
    >=Stealth,
    yline/.style={postaction={decorate}, decoration={markings, mark=at position 0.55 with {\arrow{>}}}},
    xzline/.style={dashed, postaction={decorate}, decoration={markings, mark=at position 0.55 with {\arrow{>}}}}]
    \coordinate (L) at (-1.2, 0);
    \coordinate (R) at (1.2, 0);
    \coordinate (TL) at (-2.4, 0);
    \coordinate (TR) at (2.4, 0);
    \draw[yline] (L) arc (180:0:1.2) node[midway, above] {$l+k_{12}$};
    \draw[yline] (R) arc (0:-180:1.2) node[midway, below] {$l$};
    \node at (0, 0) {$Y$};
    \draw[xzline] (TL) -- node[above] {$k_{12}$} (L);
    \draw[xzline] (TR) -- node[above] {$k_{34}$} (R);
    \draw[dashed] (TL) -- (-3.3, 0.9) node[left] {$Z_1$};
    \draw[dashed] (TL) -- (-3.3, -0.9) node[left] {$Z_2$};
    \draw[dashed] (TR) -- (3.3, 0.9) node[right] {$Z_3$};
    \draw[dashed] (TR) -- (3.3, -0.9) node[right] {$Z_4$};
    \fill (L) circle (2pt);
    \fill (R) circle (2pt);
    \fill (TL) circle (2pt);
    \fill (TR) circle (2pt);
\end{tikzpicture}
\end{minipage}
\caption{Left: tree diagram with $Z_{12}$ and $Z_{34}$ attached. Right: bubble diagram obtained by sewing the two off-shell $Y$ legs.}
\label{fig:bubble_cubic}
\end{figure}
\FloatBarrier

In figure~\ref{fig:bubble_cubic}, the two cubic $YYZ$ vertices attach to the pure $Z$ subcurrents $Z_{12}$ and $Z_{34}$, respectively. We compute these subcurrents using the BI $Z$-current recursion~\eqref{eq:BI_Z_rec}, construct the corresponding tree diagram using the $Y$-current recursion~\eqref{eq:BI_Y_rec}, and sew the two legs. Differentiating with respect to the explicit dimension factor gives
\begin{equation}
\label{eq:DI_bubble}
\begin{aligned}
&D I_{\mathrm{BI}}
=\frac{1}{16l^2(l+k_{12})^2}\\
&\qquad\quad\times
\left[
(k_1-k_2)\cdot l
+\frac{k_2^2-k_1^2}{k_{12}^2}(k_{12}\cdot l)
\right]\left[
(k_3-k_4)\cdot(l+k_{12})
+\frac{k_4^2-k_3^2}{k_{34}^2}
k_{34}\cdot(l+k_{12})
\right]\\
&\qquad\quad\times\Bigl(
\bigl[\epsilon_2\cdot(k_1+\tfrac{k_2}{2})\bigr]
\bigl[\epsilon_1\cdot(l+\tfrac{k_1}{4})\bigr]
-\bigl[\epsilon_1\cdot(k_2+\tfrac{k_1}{2})\bigr]
\bigl[\epsilon_2\cdot(l+\tfrac{k_2}{4})\bigr]\\
&\qquad\quad
-\frac12(\epsilon_1\cdot\epsilon_2)
\left[
(k_1-k_2)\cdot l+\frac{k_1^2-k_2^2}{2}
\right]\Bigr)\times\Bigl(
\bigl[\epsilon_4\cdot(k_3+\tfrac{k_4}{2})\bigr]
\bigl[\epsilon_3\cdot(l+k_{12}+\tfrac{k_3}{4})\bigr]\\
&\qquad\quad
-\bigl[\epsilon_3\cdot(k_4+\tfrac{k_3}{2})\bigr]
\bigl[\epsilon_4\cdot(l+k_{12}+\tfrac{k_4}{4})\bigr]
-\frac12(\epsilon_3\cdot\epsilon_4)
\left[
(k_3-k_4)\cdot(l+k_{12})
+\frac{k_3^2-k_4^2}{2}
\right]\Bigr).
\end{aligned}
\end{equation}

Applying the insertion or longitudinal part of the one-loop operator to this expression gives the corresponding NLSM or SG bubble integrand:
\begin{equation}
\begin{aligned}
O_N[\overline{1234}]\,I_{\mathrm{BI}}
&=\frac{1}{16l^2(l+k_{12})^2}
\left[
(k_1-k_2)\cdot l
+\frac{k_2^2-k_1^2}{k_{12}^2}(k_{12}\cdot l)
\right]\\
&\quad\times
\left[
(k_3-k_4)\cdot(l+k_{12})
+\frac{k_4^2-k_3^2}{k_{34}^2}
k_{34}\cdot(l+k_{12})
\right]
=I_{\mathrm{NLSM}},\\[3pt]
O_S\,I_{\mathrm{BI}}
&=\frac{(k_1\cdot k_2)(k_3\cdot k_4)
[(k_1-k_2)\cdot l]
[(k_3-k_4)\cdot(l+k_{12})]}
{16l^2(l+k_{12})^2}\\
&\quad\times
\left[
(k_1-k_2)\cdot l
+\frac{k_2^2-k_1^2}{k_{12}^2}(k_{12}\cdot l)
\right]\\
&\quad\times
\left[
(k_3-k_4)\cdot(l+k_{12})
+\frac{k_4^2-k_3^2}{k_{34}^2}
k_{34}\cdot(l+k_{12})
\right]
=I_{\mathrm{SG}}.
\end{aligned}
\label{eq:bubble_match}
\end{equation}

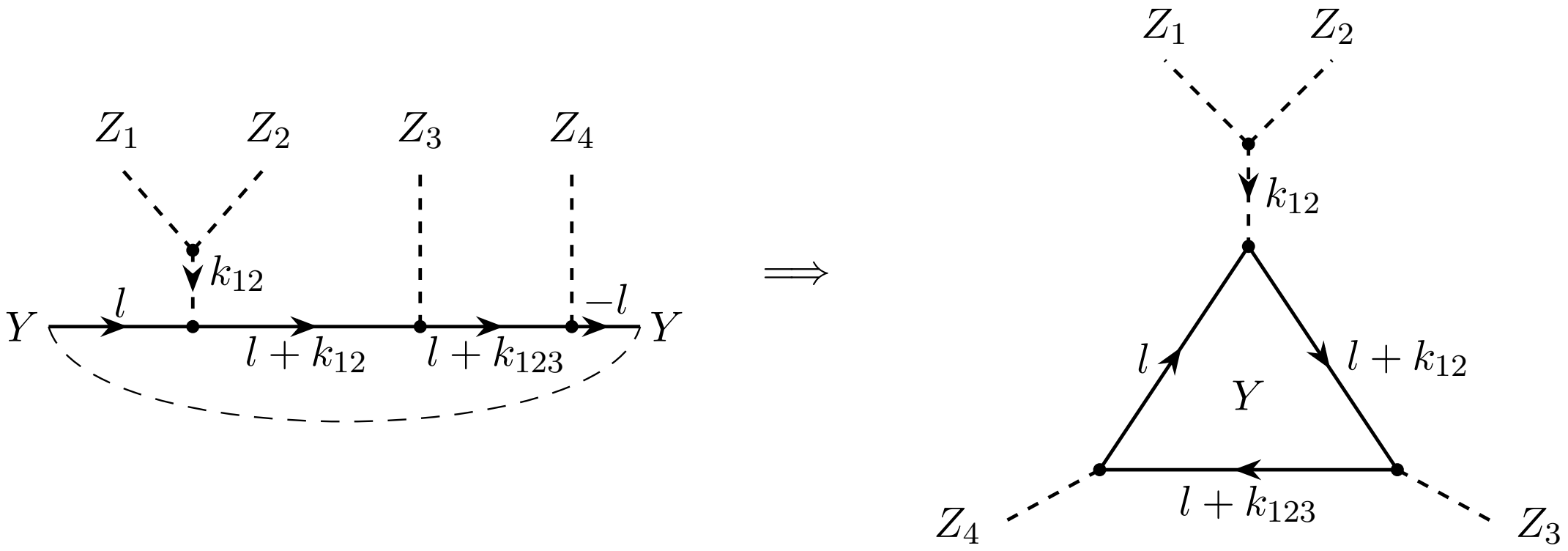
\begin{figure}[!htbp]
\centering
\begin{minipage}[c]{0.44\linewidth}
\centering
\begin{tikzpicture}[scale=0.84, line width=0.9pt,
    >=Stealth,
    yline/.style={postaction={decorate}, decoration={markings, mark=at position 0.55 with {\arrow{>}}}},
    xzline/.style={dashed, postaction={decorate}, decoration={markings, mark=at position 0.55 with {\arrow{>}}}},
    sewing/.style={line width=0.45pt, dash pattern=on 4.8pt off 3.8pt}]
    \coordinate (yl) at (-3.18,0);
    \coordinate (yr) at (3.18,0);
    \coordinate (a0) at (-1.63,0);
    \coordinate (a1) at (0.815,0);
    \coordinate (a2) at (2.445,0);
    \coordinate (z1) at (-2.445,1.75);
    \coordinate (z2) at (-0.815,1.75);
    \coordinate (z3) at (0.815,1.75);
    \coordinate (z4) at (2.445,1.75);
    \draw[sewing] (yl) .. controls (-2.78,-1.36) and (2.78,-1.36) .. (yr);
    \draw[yline] (yl) node[left=2pt,inner sep=0pt] {$Y$} -- node[above,inner sep=2pt] {$l$} (a0);
    \draw[yline] (a0) -- node[below,inner sep=2pt] {$l+k_{12}$} (a1);
    \draw[yline] (a1) -- node[below,inner sep=2pt] {$l+k_{123}$} (a2);
    \draw[yline] (a2) -- node[above,inner sep=2pt] {$-l$} (yr) node[right=2pt,inner sep=0pt] {$Y$};
    \draw[dashed] (a1) -- (z3);
    \draw[dashed] (a2) -- (z4);
    \coordinate (b0) at (-1.63,0.82);
    \draw[xzline] (b0) -- node[right,pos=0.30] {$k_{12}$} (a0);
    \draw[dashed] (b0) -- (z1);
    \draw[dashed] (b0) -- (z2);
    \node[above] at (z1) {$Z_1$};
    \node[above] at (z2) {$Z_2$};
    \node[above] at (z3) {$Z_3$};
    \node[above] at (z4) {$Z_4$};
    \fill (a0) circle (2pt);
    \fill (a1) circle (2pt);
    \fill (a2) circle (2pt);
    \fill (b0) circle (2pt);
\end{tikzpicture}
\end{minipage}\begin{minipage}[c]{0.10\linewidth}
\centering
\(\Longrightarrow\)
\end{minipage}\begin{minipage}[c]{0.44\linewidth}
\centering
\begin{tikzpicture}[scale=0.84, line width=0.9pt,
    >=Stealth,
    yline/.style={postaction={decorate}, decoration={markings, mark=at position 0.55 with {\arrow{>}}}},
    xzline/.style={dashed, postaction={decorate}, decoration={markings, mark=at position 0.55 with {\arrow{>}}}}]
    \coordinate (top) at (0, 1.4);
    \coordinate (left) at (-1.6, -1.0);
    \coordinate (right) at (1.6, -1.0);
    \coordinate (tree) at (0, 2.5);
    \draw[yline] (left) -- node[left, xshift=-2pt] {$l$} (top);
    \draw[yline] (top) -- node[right, xshift=2pt] {$l+k_{12}$} (right);
    \draw[yline] (right) -- node[below] {$l+k_{123}$} (left);
    \node at (0, -0.2) {$Y$};
    \draw[xzline] (tree) -- node[right] {$k_{12}$} (top);
    \draw[dashed] (tree) -- (-0.9, 3.4) node[above] {$Z_1$};
    \draw[dashed] (tree) -- (0.9, 3.4) node[above] {$Z_2$};
    \draw[dashed] (right) -- (2.7, -1.6) node[right] {$Z_3$};
    \draw[dashed] (left) -- (-2.7, -1.6) node[left] {$Z_4$};
    \fill (top) circle (2pt);
    \fill (left) circle (2pt);
    \fill (right) circle (2pt);
    \fill (tree) circle (2pt);
\end{tikzpicture}
\end{minipage}
\caption{Left: tree diagram with $Z_{12}$, $Z_3$, and $Z_4$ attached. Right: triangle diagram obtained by sewing the two off-shell $Y$ legs.}
\label{fig:triangle_cubic}
\end{figure}

We next consider the triangle diagram in figure~\ref{fig:triangle_cubic}.

\FloatBarrier

\FloatBarrier

The three cubic $YYZ$ vertices in figure~\ref{fig:triangle_cubic} attach to $Z_{12}$, $Z_3$, and $Z_4$, respectively. The subcurrent $Z_{12}$ was computed for the bubble diagram above. We construct the corresponding one-loop integrand by Berends--Giele recursion and sewing. Applying the two transmutation operators separately gives
\begin{equation}
\begin{aligned}
O_N[\overline{1234}]\,I_{\mathrm{BI}}
&=\frac{
\left[
(k_1-k_2)\cdot l+
\frac{k_2^2-k_1^2}{k_{12}^2}(k_{12}\cdot l)
\right]}
{8l^2(l+k_{12})^2(l+k_{123})^2}
\left[k_3\cdot(l+k_{12})+\frac{k_3^2}{2}\right]\\
&\quad\times\left[k_4\cdot(l+k_{123})+\frac{k_4^2}{2}\right]
=I_{\mathrm{NLSM}},\\[3pt]
O_S\,I_{\mathrm{BI}}
&=\frac{(k_1\cdot k_2)[(k_1-k_2)\cdot l]}
{8l^2(l+k_{12})^2(l+k_{123})^2}
\left[
(k_1-k_2)\cdot l+
\frac{k_2^2-k_1^2}{k_{12}^2}(k_{12}\cdot l)
\right]\\
&\quad\times
[k_3\cdot(l+k_{12})]
\left[k_3\cdot(l+k_{12})+\frac{k_3^2}{2}\right]\\
&\quad\times
[k_4\cdot(l+k_{123})]
\left[k_4\cdot(l+k_{123})+\frac{k_4^2}{2}\right]
=I_{\mathrm{SG}}.
\end{aligned}
\label{eq:triangle_match}
\end{equation}

\begin{figure}[!htbp]
\centering
\begin{minipage}[c]{0.44\linewidth}
\centering
\begin{tikzpicture}[scale=0.84, line width=0.9pt,
    >=Stealth,
    yline/.style={postaction={decorate}, decoration={markings, mark=at position 0.55 with {\arrow{>}}}},
    xzline/.style={dashed, postaction={decorate}, decoration={markings, mark=at position 0.55 with {\arrow{>}}}},
    sewing/.style={line width=0.45pt, dash pattern=on 4.8pt off 3.8pt}]
    \coordinate (yl) at (-3.18,0);
    \coordinate (yr) at (3.18,0);
    \coordinate (a0) at (-2.445,0);
    \coordinate (a1) at (-0.815,0);
    \coordinate (a2) at (0.815,0);
    \coordinate (a3) at (2.445,0);
    \coordinate (z1) at (-2.445,1.75);
    \coordinate (z2) at (-0.815,1.75);
    \coordinate (z3) at (0.815,1.75);
    \coordinate (z4) at (2.445,1.75);
    \draw[sewing] (yl) .. controls (-2.78,-1.36) and (2.78,-1.36) .. (yr);
    \draw[yline] (yl) node[left=2pt,inner sep=0pt] {$Y$} -- node[above,inner sep=2pt] {$l$} (a0);
    \draw[yline] (a0) -- node[below,inner sep=2pt] {$l+k_1$} (a1);
    \draw[yline] (a1) -- node[below,inner sep=2pt] {$l+k_{12}$} (a2);
    \draw[yline] (a2) -- node[below,inner sep=2pt] {$l+k_{123}$} (a3);
    \draw[yline] (a3) -- node[above,inner sep=2pt] {$-l$} (yr) node[right=2pt,inner sep=0pt] {$Y$};
    \draw[dashed] (a0) -- (z1);
    \draw[dashed] (a1) -- (z2);
    \draw[dashed] (a2) -- (z3);
    \draw[dashed] (a3) -- (z4);
    \node[above] at (z1) {$Z_1$};
    \node[above] at (z2) {$Z_2$};
    \node[above] at (z3) {$Z_3$};
    \node[above] at (z4) {$Z_4$};
    \fill (a0) circle (2pt);
    \fill (a1) circle (2pt);
    \fill (a2) circle (2pt);
    \fill (a3) circle (2pt);
\end{tikzpicture}
\end{minipage}\begin{minipage}[c]{0.10\linewidth}
\centering
\(\Longrightarrow\)
\end{minipage}\begin{minipage}[c]{0.44\linewidth}
\centering
\begin{tikzpicture}[scale=0.84, line width=0.9pt,
    >=Stealth,
    yline/.style={postaction={decorate}, decoration={markings, mark=at position 0.55 with {\arrow{>}}}}]
    \coordinate (BL) at (-1.4, -1.1);
    \coordinate (BR) at (1.4, -1.1);
    \coordinate (TR) at (1.4, 1.1);
    \coordinate (TL) at (-1.4, 1.1);
    \draw[yline] (TL) -- node[left] {$l$} (BL);
    \draw[yline] (TR) -- node[above] {$l+k_{123}$} (TL);
    \draw[yline] (BR) -- node[right] {$l+k_{12}$} (TR);
    \draw[yline] (BL) -- node[below] {$l+k_1$} (BR);
    \node at (0, 0) {$Y$};
    \draw[dashed] (BL) -- (-2.3, -1.9) node[below left] {$Z_1$};
    \draw[dashed] (BR) -- (2.3, -1.9) node[below right] {$Z_2$};
    \draw[dashed] (TR) -- (2.3, 1.9) node[above right] {$Z_3$};
    \draw[dashed] (TL) -- (-2.3, 1.9) node[above left] {$Z_4$};
    \fill (BL) circle (2pt);
    \fill (BR) circle (2pt);
    \fill (TR) circle (2pt);
    \fill (TL) circle (2pt);
\end{tikzpicture}
\end{minipage}
\caption{Left: tree diagram with four cubic $YYZ$ vertices. Right: box diagram obtained by sewing the two off-shell $Y$ legs.}
\label{fig:box_cubic}
\end{figure}
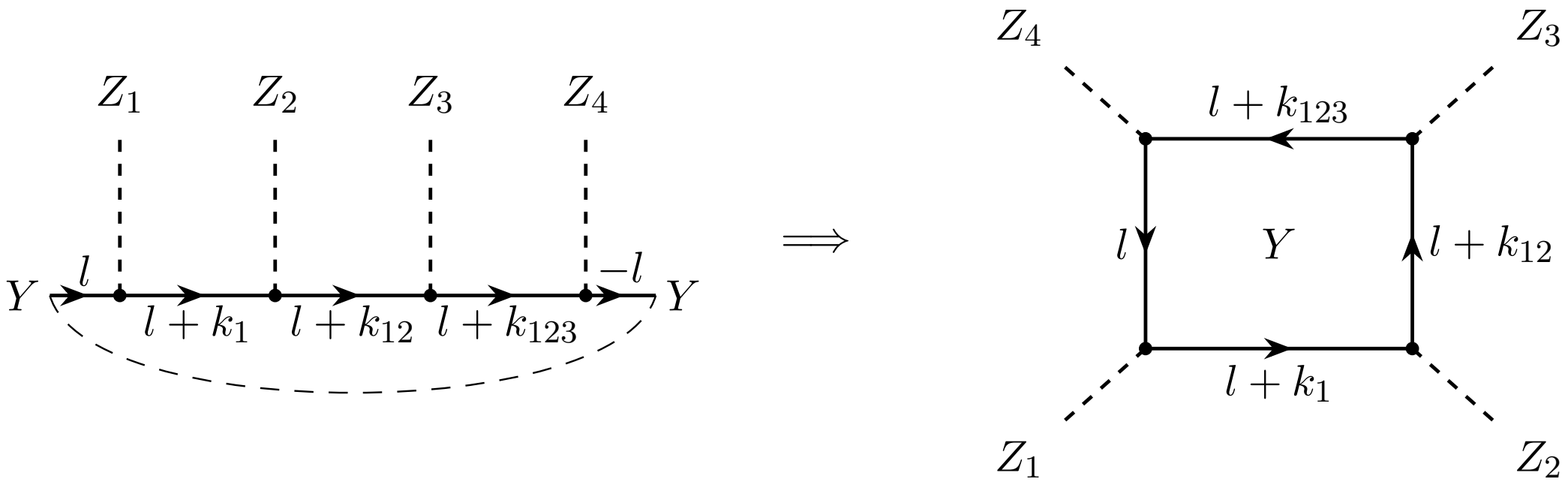

We next consider the box diagram in figure~\ref{fig:box_cubic}.

\FloatBarrier

\FloatBarrier

In figure~\ref{fig:box_cubic}, each of the four external legs attaches to a different cubic $YYZ$ vertex. We construct the BI integrand by Berends--Giele recursion and sewing. Differentiation with respect to the explicit dimension factor gives
\begin{equation}
\begin{aligned}
D I_{\mathrm{BI}}
&=\frac{1}
{4l^2(l+k_1)^2(l+k_{12})^2(l+k_{123})^2}\\
&\quad\times
\left[
\left(k_1\cdot l+\frac{k_1^2}{2}\right)
(\epsilon_1\cdot l)
+\frac{k_1\cdot l}{2}(\epsilon_1\cdot k_1)
\right]\\
&\quad\times
\left[
\left(k_2\cdot(l+k_1)+\frac{k_2^2}{2}\right)
\epsilon_2\cdot(l+k_1)
+\frac{k_2\cdot(l+k_1)}{2}(\epsilon_2\cdot k_2)
\right]\\
&\quad\times
\left[
\left(k_3\cdot(l+k_{12})+\frac{k_3^2}{2}\right)
\epsilon_3\cdot(l+k_{12})
+\frac{k_3\cdot(l+k_{12})}{2}(\epsilon_3\cdot k_3)
\right]\\
&\quad\times
\left[
\left(k_4\cdot(l+k_{123})+\frac{k_4^2}{2}\right)
\epsilon_4\cdot(l+k_{123})
+\frac{k_4\cdot(l+k_{123})}{2}(\epsilon_4\cdot k_4)
\right].
\end{aligned}
\label{eq:DI_box}
\end{equation}

Applying the insertion or longitudinal derivatives to this expression gives
\begin{equation}
\begin{aligned}
O_N[\overline{1234}]\,I_{\mathrm{BI}}
&=\frac{
\left(k_1\cdot l+\frac{k_1^2}{2}\right)
\left(k_2\cdot(l+k_1)+\frac{k_2^2}{2}\right)}
{4l^2(l+k_1)^2(l+k_{12})^2(l+k_{123})^2}\\
&\quad\times
\left(k_3\cdot(l+k_{12})+\frac{k_3^2}{2}\right)
\left(k_4\cdot(l+k_{123})+\frac{k_4^2}{2}\right)
=I_{\mathrm{NLSM}},\\[3pt]
O_S\,I_{\mathrm{BI}}
&=\frac{
(k_1\cdot l)
\left(k_1\cdot l+\frac{k_1^2}{2}\right)
[k_2\cdot(l+k_1)]}
{4l^2(l+k_1)^2(l+k_{12})^2(l+k_{123})^2}\\
&\quad\times
\left(k_2\cdot(l+k_1)+\frac{k_2^2}{2}\right)
[k_3\cdot(l+k_{12})]
\left(k_3\cdot(l+k_{12})+\frac{k_3^2}{2}\right)\\
&\quad\times
[k_4\cdot(l+k_{123})]
\left(k_4\cdot(l+k_{123})+\frac{k_4^2}{2}\right)
=I_{\mathrm{SG}}.
\end{aligned}
\label{eq:box_match}
\end{equation}

The nonzero NLSM results above all come from Feynman diagrams compatible with the color ordering $(1,2,3,4)$. Finally, we consider the bubble to which $Z_{13}$ and $Z_{24}$ attach, so as to compare how the insertion and longitudinal operators act on this diagram.

\FloatBarrier

\begin{figure}[!htbp]
\centering
\begin{minipage}[c]{0.44\linewidth}
\centering
\begin{tikzpicture}[scale=0.84, line width=0.9pt,
    >=Stealth,
    yline/.style={postaction={decorate}, decoration={markings, mark=at position 0.55 with {\arrow{>}}}},
    xzline/.style={dashed, postaction={decorate}, decoration={markings, mark=at position 0.55 with {\arrow{>}}}},
    sewing/.style={line width=0.45pt, dash pattern=on 4.8pt off 3.8pt}]
    \coordinate (yl) at (-3.18,0);
    \coordinate (yr) at (3.18,0);
    \coordinate (a0) at (-1.63,0);
    \coordinate (a1) at (1.63,0);
    \coordinate (z1) at (-2.445,1.75);
    \coordinate (z3) at (-0.815,1.75);
    \coordinate (z2) at (0.815,1.75);
    \coordinate (z4) at (2.445,1.75);
    \draw[sewing] (yl) .. controls (-2.78,-1.36) and (2.78,-1.36) .. (yr);
    \draw[yline] (yl) node[left=2pt,inner sep=0pt] {$Y$} -- node[above,inner sep=2pt] {$l$} (a0);
    \draw[yline] (a0) -- node[below,inner sep=2pt] {$l+k_{13}$} (a1);
    \draw[yline] (a1) -- node[above,inner sep=2pt] {$-l$} (yr) node[right=2pt,inner sep=0pt] {$Y$};
    \coordinate (b0) at (-1.63,0.82);
    \draw[xzline] (b0) -- node[right,pos=0.30] {$k_{13}$} (a0);
    \draw[dashed] (b0) -- (z1);
    \draw[dashed] (b0) -- (z3);
    \coordinate (b1) at (1.63,0.82);
    \draw[xzline] (b1) -- node[left,pos=0.30] {$k_{24}$} (a1);
    \draw[dashed] (b1) -- (z2);
    \draw[dashed] (b1) -- (z4);
    \node[above] at (z1) {$Z_1$};
    \node[above] at (z2) {$Z_2$};
    \node[above] at (z3) {$Z_3$};
    \node[above] at (z4) {$Z_4$};
    \fill (a0) circle (2pt);
    \fill (a1) circle (2pt);
    \fill (b0) circle (2pt);
    \fill (b1) circle (2pt);
\end{tikzpicture}
\end{minipage}\begin{minipage}[c]{0.10\linewidth}
\centering
\(\Longrightarrow\)
\end{minipage}\begin{minipage}[c]{0.44\linewidth}
\centering
\begin{tikzpicture}[scale=0.78, line width=0.9pt,
    >=Stealth,
    yline/.style={postaction={decorate}, decoration={markings, mark=at position 0.55 with {\arrow{>}}}},
    xzline/.style={dashed, postaction={decorate}, decoration={markings, mark=at position 0.55 with {\arrow{>}}}}]
    \coordinate (L) at (-1.2, 0);
    \coordinate (R) at (1.2, 0);
    \coordinate (TL) at (-2.4, 0);
    \coordinate (TR) at (2.4, 0);
    \draw[yline] (L) arc (180:0:1.2) node[midway, above] {$l+k_{13}$};
    \draw[yline] (R) arc (0:-180:1.2) node[midway, below] {$l$};
    \node at (0, 0) {$Y$};
    \draw[xzline] (TL) -- node[above] {$k_{13}$} (L);
    \draw[xzline] (TR) -- node[above] {$k_{24}$} (R);
    \draw[dashed] (TL) -- (-3.3, 0.9) node[left] {$Z_1$};
    \draw[dashed] (TL) -- (-3.3, -0.9) node[left] {$Z_3$};
    \draw[dashed] (TR) -- (3.3, 0.9) node[right] {$Z_2$};
    \draw[dashed] (TR) -- (3.3, -0.9) node[right] {$Z_4$};
    \fill (L) circle (2pt);
    \fill (R) circle (2pt);
    \fill (TL) circle (2pt);
    \fill (TR) circle (2pt);
\end{tikzpicture}
\end{minipage}
\caption{Left: tree diagram with $Z_{13}$ and $Z_{24}$ attached. Right: bubble diagram obtained by sewing the two off-shell $Y$ legs.}
\label{fig:bubble_cross}
\end{figure}
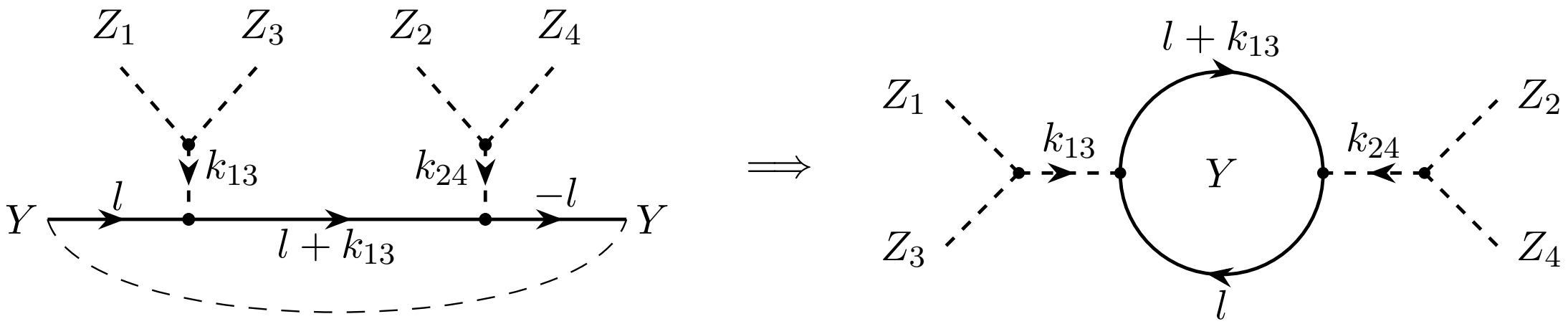
\FloatBarrier

The BI integrand in figure~\ref{fig:bubble_cross} follows from that in figure~\ref{fig:bubble_cubic} by exchanging external legs 2 and 3. Neither $13$ nor $24$ is a cyclically contiguous subword of $(1,2,3,4)$, so the insertion operators eliminate this diagram. The longitudinal operators impose no such restriction from color ordering. The results are
\begin{equation}
\begin{aligned}
&O_N[\overline{1234}]\,I_{\mathrm{BI}}=0,\\
&O_S\,I_{\mathrm{BI}}
=\frac{(k_1\cdot k_3)(k_2\cdot k_4)
[(k_1-k_3)\cdot l]
[(k_2-k_4)\cdot(l+k_{13})]}
{16l^2(l+k_{13})^2}\\
&\qquad\times
\left[
(k_1-k_3)\cdot l+
\frac{k_3^2-k_1^2}{k_{13}^2}(k_{13}\cdot l)
\right]\\
&\qquad\times
\left[
(k_2-k_4)\cdot(l+k_{13})+
\frac{k_4^2-k_2^2}{k_{24}^2}
k_{24}\cdot(l+k_{13})
\right]
=I_{\mathrm{SG}}.
\end{aligned}
\label{eq:cross_bubble_match}
\end{equation}

These five Feynman diagrams verify the diagram-by-diagram relations for the two one-loop transmutation operators. Both operators eliminate the quartic-vertex contribution in figure~\ref{fig:four_pt_vertex}. For the remaining cubic diagrams, the insertion operators eliminate contributions incompatible with the specified color ordering. The longitudinal operators impose no restriction on color ordering. All nonzero results agree with the corresponding NLSM or SG integrands, and the transmutation operators preserve the propagator structure at fixed loop-momentum routing.

\section{Conclusions and outlook}
\label{sec:conclusion}

We extended the tree-level unifying relations between BI and NLSM and between BI and SG to multiparticle currents. The BI--NLSM relations allow all external legs to be off-shell, while the BI--SG relations require the external $Z$ legs to be on-shell. The additional term in the BI--SG $X$-current relation vanishes when the on-shell amplitude is extracted.

By sewing two off-shell $Y$ legs, we derived one-loop transmutation operators and established diagram-by-diagram relations for $Y$-loop Feynman integrands in the $(X,Y,Z)$ representation. We verified these relations using four-point bubble, triangle, and box diagrams.

In this work we considered one-loop diagrams. A natural question is how to extend this construction to higher-loop integrands and how the tree-level transmutation operators change when multiple pairs of off-shell external legs are sewn together. Several multiloop off-shell recursion methods are available~\cite{Gomez:2022dzk,Lee:2022aiu,Cho:2023binary,Tao:2025lhi,Tao:2025biad,Tao:2026ym}, providing a starting point for these questions.

Berends--Giele recursion and transmutation operators have also been studied in (A)dS backgrounds~\cite{Tao:2022nqc,Gomez:2021qfd,Armstrong:2022csc,Chen:2023woh}. These methods may help extend the off-shell unifying relations to curved spacetime.

\acknowledgments

We thank Yi-Xiao Tao in particular for valuable discussions throughout this work. We acknowledge the use of ChatGPT (OpenAI) to assist with writing. The author takes full responsibility for all scientific results, interpretations, and conclusions presented in this work.

\appendix

\section{Proofs of the tree-level current relations}
\label{app:tree_proofs}

\subsection{Vanishing of the quartic-vertex contributions}
\label{app:ternary}

For BI multiparticle currents with the single-particle boundary conditions~\eqref{eq:BI_1pt}, the free barred indices are always carried by momenta. If a free unbarred index is carried by a momentum, the corresponding monomial contains at least one polarization inner product $\epsilon_a\cdot\epsilon_b$. We proceed by induction on the number of external legs in the current.

In the single-particle case, any free unbarred index is carried by $\epsilon_a^\mu$ and the free barred index by $k_a^{\bar\mu}$. Assume that the stated properties hold for all shorter subcurrents. In eqs.~\eqref{eq:BI_X_rec}--\eqref{eq:BI_Z_rec}, the two sets of Lorentz indices contract separately. A free barred index is carried either by a momentum or by the corresponding index of a shorter subcurrent, and hence by a momentum in either case by induction.

If the free unbarred index is inherited from a subcurrent, the accompanying polarization inner product remains in the product whenever a momentum carries that index. If the free index is carried by an explicit momentum in the recursion relation, the unbarred indices of the two subcurrents contract with one another. By the induction hypothesis, if both indices are carried by polarization vectors, the contraction directly produces a polarization inner product. If at least one index is carried by a momentum, the corresponding subcurrent monomial already contains a polarization inner product. Thus every monomial contains a polarization inner product whenever a momentum carries the free unbarred index. The same argument shows that contracting two currents with disjoint external-leg label sets in the unbarred indices gives a polarization inner product in every term.

In the quartic-vertex terms of a pure $Z$ current, these polarization inner products involve only $Z$ legs. For the $Y$ current, the quartic terms in eq.~\eqref{eq:BI_Y_rec} contract either two pure $Z$ currents or a pure $Z$ current with a $Y$ current. In the latter case the free index comes from another pure $Z$ current. The terms that survive $T_{ij}$ contain an inner product of two $Z$-leg polarization vectors. In the contraction of $Z_Q$ with $X_R$, a quartic term first contracts two of the subcurrents composing $X_R$ and then contracts the third with $Z_Q$. The sets of external-leg labels involved in the two contractions are disjoint, and each contraction produces a polarization inner product. The trace operator $T_{ij}$ removes at most one of them. The remaining inner product between $Z$ legs makes the quartic-vertex term vanish under the insertion or longitudinal operators.

\subsection{Contiguous and cyclically contiguous subwords in the NLSM current relations}
\label{app:nlsm_z}

\paragraph{Pure $Z$ subwords that are not cyclically contiguous.}
Let $N$ be a pure $Z$ subword that is not cyclically contiguous. For any set of external-leg labels $A$, we have
\begin{equation}
    T_N\big(k_{A,\mu} Z_N^{\mu\bar\nu}\big)=0.
    \label{eq:lem2}
\end{equation}
Following the label order in $Pn$, divide $N$ into maximal cyclically contiguous subwords. For a subword in $I_{ij}$, the label preceding its first leg lies outside $N$. For a subword in $I_{ji}$, the label following its last leg lies outside $N$. The other derivative in each corresponding insertion operator involves an inner product with $k_j$, and $j$ is also outside $N$. Each subword therefore requires one inner product of a polarization with a momentum outside $N$. Since $Z_N$ contains only momenta in $N$, each term of $k_{A,\mu} Z_N^{\mu\bar\nu}$ contains at most one such inner product. There are at least two mutually nonadjacent cyclically contiguous subwords in $N$, so eq.~\eqref{eq:lem2} gives zero.

\paragraph{Noncontiguous subwords with one $Y$ leg.}
Here we take $j=n$. Let $N\subseteq P$ be noncontiguous and contain the $Y$ leg $i$, with all other legs in $Z$ states. Then
\begin{equation}
    T_{in} T_{N\setminus i} (Y_N\cdot Y_n) = 0 \,.
    \label{eq:lem3}
\end{equation}

Since $Y_n^\mu=\epsilon_n^\mu$, $T_{in}$ selects only terms in $Y_N^\mu$ proportional to $\epsilon_i^\mu$. The remaining polarization--momentum inner products involve only momenta in $N$. Since $N$ contains $i$ and is noncontiguous, there is at least one $a\in N$ with $a<i$ and $a+1\notin N$, or at least one $b\in N$ with $b>i$ and $b-1\notin N$. Since $n\notin N$, the corresponding $T_a$ or $T_b$ gives zero.

\paragraph{Cyclically contiguous pure $Z$ subwords.}
We prove eq.~\eqref{eq:NLSM_Z_general} by induction on the word length. For $M=\{a\}$, we have $Z_a^{\mu\bar\nu}=\epsilon_a^\mu k_a^{\bar\nu}$. The two derivatives give the indicators for whether the corresponding labels belong to $A$. Multiplying by $\bar Z_a^{\bar\nu}=k_a^{\bar\nu}$ gives the single-particle relations for the two intervals.

For $|M|>1$, we expand eq.~\eqref{eq:BI_Z_rec}. The quartic-vertex terms and those containing two $Z$ subcurrents contracted directly in their unbarred indices give zero. By eq.~\eqref{eq:lem2}, the sum over $M=Q\sqcup R$ receives contributions only when both $Q,R$ are cyclically contiguous subwords. The two subcurrents have disjoint external-leg label sets, so
\begin{align}
 &T_M\big(k_{A,\mu} Z_M^{\mu\bar\nu}\big)
   =\frac{1}{2\sqrt2\,k_M^2}
       \sum_{M=Q\sqcup R} k_{M\bar\sigma}\Big[
    T_Q\big((k_Q+2k_R)_\rho Z_Q^{\rho\bar\sigma}\big)
    T_R\big(k_{A,\mu} Z_R^{\mu\bar\nu}\big) \nonumber\\
 &\hspace{6em}-
    T_Q\big((k_Q+2k_R)_\rho Z_Q^{\rho\bar\nu}\big)
    T_R\big(k_{A,\mu} Z_R^{\mu\bar\sigma}\big)\Big],
    \label{eq:lem4_step1}
\end{align}
where the sum runs only over pairs of cyclically contiguous subwords. The differentiated contraction is linear in the momentum used for the contraction. Thus, in applying eq.~\eqref{eq:NLSM_Z_general} to the shorter subwords for $k_Q+2k_R$, we take $A=Q$ and $A=R$ separately, multiply the second result by $2$, and add.

For $M\subseteq I_{ij}$, if $M=QR$, the label preceding $Q$ and the label $j$ are both outside $M$, so the factor containing $T_Q$ vanishes. If $M=RQ$, the label preceding $Q$ belongs to $R$, and $T_Q$ acting on the contraction with $k_Q+2k_R$ gives $2\bar Z_Q$. The first label of $R$ agrees with that of $M$, so the coefficient from $T_R$ is $\mathbf 1_{\underline M-1\in A}-\mathbf 1_{j\in A}$. Substituting into eq.~\eqref{eq:lem4_step1} gives
\begin{equation}
 T_M\big(k_{A,\mu} Z_M^{\mu\bar\nu}\big)=
 \frac{\mathbf 1_{\underline M-1\in A}-\mathbf 1_{j\in A}}{\sqrt2\,k_M^2}
 \sum_{M=RQ}
 \big[(\bar Z_Q\cdot k_M)\bar Z_R^{\bar\nu}
      -(\bar Z_R\cdot k_M)\bar Z_Q^{\bar\nu}\big]
 =(\mathbf 1_{\underline M-1\in A}-\mathbf 1_{j\in A})\bar Z_M^{\bar\nu}.
\end{equation}
The last equality uses eq.~\eqref{eq:NLSM_Z_rec}.

For $M\subseteq I_{ji}$, if $M=RQ$, the label following $Q$ and the label $j$ are both outside $M$, so the factor containing $T_Q$ vanishes. If $M=QR$, the label following $Q$ belongs to $R$, and $T_Q$ gives $-2\bar Z_Q$. The last label of $R$ agrees with that of $M$, so the coefficient from $T_R$ is $\mathbf 1_{j\in A}-\mathbf 1_{\overline M+1\in A}$. Substituting these factors into eq.~\eqref{eq:lem4_step1} and using eq.~\eqref{eq:NLSM_Z_rec} gives $(\mathbf 1_{j\in A}-\mathbf 1_{\overline M+1\in A})\bar Z_M^{\bar\nu}$. We use the ordering of $I_{ji}$ here, so this step also applies to cyclically contiguous subwords that cross $n,1$.

\subsection{\texorpdfstring{The $Y$-current relation between BI and NLSM}{The Y-current relation between BI and NLSM}}
\label{app:nlsm_y}

Set $j=n$ and let $M$ be a contiguous subword containing the $Y$ leg $i$. We expand the BI $Y$ current using eq.~\eqref{eq:BI_Y_rec}, contract it with $Y_n^\mu=\epsilon_n^\mu$, and apply the trace and the appropriate insertion operators. This gives
\begin{align}
    &T_{M\setminus i} T_{in} (Y_M\cdot Y_n) = T_{in} T_{M\setminus i} \frac{1}{2\sqrt{2}\,k_M^2} \sum_{M=Q\sqcup R} \Big[ (k_{M\rho} k_{R\bar{\mu}} + k_{M\bar{\mu}} k_{R\rho}) Z_Q^{\rho\bar{\mu}} (Y_R\cdot Y_n) \nonumber\\
    &\qquad + \underbrace{(k_M\cdot Y_n) k_{R\bar{\mu}} Z_Q^{\rho\bar{\mu}} Y_{R\rho} - 2 k_{M\bar{\mu}} (k_R\cdot Y_n) Z_Q^{\rho\bar{\mu}} Y_{R\rho}}_{\text{(I)}} \nonumber\\
    &\qquad + \underbrace{k_{M\bar{\mu}} k_{R\rho} Z_Q^{\mu\bar{\mu}} Y_R^\rho Y_{n\mu} - 2 k_{M\rho} k_{R\bar{\mu}} Z_Q^{\mu\bar{\mu}} Y_R^\rho Y_{n\mu}}_{\text{(II)}} \Big] \nonumber\\
    &\quad + T_{in} T_{M\setminus i} \frac{1}{8\,k_M^2} \sum_{M=Q\sqcup R\sqcup S}\mkern-6mu k_{M\bar{\mu}} k_{S\bar{\rho}} \Big[ -Z_Q^{\rho\bar{\mu}} Z_{R\rho}{}^{\bar{\rho}} (Y_S\cdot Y_n) \nonumber\\
    &\qquad - Z_Q^{\mu\bar{\mu}} Z_R^{\rho\bar{\rho}} Y_{S\rho} Y_{n\mu} + 2 Z_Q^{\rho\bar{\mu}} Z_R^{\mu\bar{\rho}} Y_{S\rho} Y_{n\mu} \Big] \,.
    \label{eq:BI_Y_expand}
\end{align}
Appendix~\ref{app:ternary} gives the conditions under which the quartic-vertex terms vanish. In group (I), $\epsilon_n$ contracts with a momentum, so $T_{in}$ gives zero. In group (II), $Z_Q^{\mu\bar\mu}Y_{n\mu}$ can produce $\epsilon_i\cdot\epsilon_n$ only if $i\in Q$. In this case $Y_R^\rho=0$, since $R$ contains only $Z$ legs and every term in eq.~\eqref{eq:BI_Y_rec} contains a shorter $Y$ current. Thus
\begin{equation}
    T_{M\setminus i} T_{in} (Y_M\cdot Y_n) = \frac{1}{2\sqrt{2}\,k_M^2} \sum_{\substack{M=Q\sqcup R \\ i\in R}} T_Q\Big[ (k_{M\rho} k_{R\bar{\mu}} + k_{M\bar{\mu}} k_{R\rho}) Z_Q^{\rho\bar{\mu}} \Big]\, T_{R\setminus i} T_{in} (Y_R\cdot Y_n) \,.
    \label{eq:BI_Y_survive}
\end{equation}

\paragraph{Contraction of two $Y$ currents.}
In eq.~\eqref{eq:lem8}, $Q,R$ are cyclically contiguous subwords, so $1$ may follow $n$. We use the order within each subword to distinguish left and right. When the trace operator $T_{ij}$ acts on $Y_Q\cdot Y_R$, we need only the terms in $Y_Q^\mu$ proportional to $\epsilon_i^\mu$ and those in $Y_R^\nu$ proportional to $\epsilon_j^\nu$. Since $Q,R$ have disjoint sets of external-leg labels, the insertion operators act separately on the corresponding coefficients in the two currents. Below, $B$ denotes either $Q$ or $R$, and $h$ is its $Y$ leg.

We proceed by induction on $|B|$. In the single-particle case, the coefficient is $1$. By eq.~\eqref{eq:BI_Y_rec}, the coefficient of $\epsilon_h^\mu$ comes from terms in $B=U\sqcup V$ that contain $Z_UY_V$ with $h\in V$. Terms containing additional polarization inner products vanish under the insertion operators. If $U$ is not cyclically contiguous, eq.~\eqref{eq:lem2} eliminates the corresponding terms. We now take $U$ to be a cyclically contiguous subword, so it lies entirely on one side of $h$.

For $B=Q$ we have $i\in V$ and $j\notin B$. If $U$ is to the right of $i$ and does not reach the right end of $B$, take $a=\overline U+1\in V$. Then $T_a=\mathcal T_{a-1,a,j}$, and both $a-1=\overline U$ and $j$ lie outside $V$. If $U$ is to the left of $i$ and does not reach the left end of $B$, take $a=\underline U-1\in V$. Then $T_a=\mathcal T_{j,a,a+1}$, and both $j$ and $a+1=\underline U$ lie outside $V$. The coefficient of $\epsilon_i^\mu$ contains only the momenta and polarization vectors in $V$, so both derivatives in $T_a$ give zero in either case. A contribution is therefore possible only when $U$ occupies one end of $B$.

For $B=R$ we have $j\in V$. If $U$ lies to the left of $j$, then $U\subseteq I_{ij}$ and the endpoint coefficient in eq.~\eqref{eq:NLSM_Z_general} for contraction with $k_A$ is $\mathbf 1_{\underline U-1\in A}-\mathbf 1_{j\in A}$. Take $A=B$ and $A=V$ in turn. If $U$ does not reach the left end of $B$, then $\underline U-1$ and $j$ both lie in $V$, and the contractions with $k_B$ and $k_V$ both give zero. If $U$ reaches the left end, then $\underline U-1\notin B$ and both coefficients are $-1$. If $U$ lies to the right of $j$, then $U\subseteq I_{ji}$, and the endpoint coefficient for contraction with $k_A$ is $\mathbf 1_{j\in A}-\mathbf 1_{\overline U+1\in A}$. If $U$ does not reach the right end of $B$, then $\overline U+1$ and $j$ both lie in $V$ and both coefficients are zero. If $U$ reaches the right end, then $\overline U+1\notin B$ and both coefficients are $+1$.

For $B=Q$, when $U$ occupies the left or right end, eq.~\eqref{eq:NLSM_Z_general} likewise gives the coefficients $-1$ and $+1$, respectively. In every surviving term, $V$ is a cyclically contiguous subword. Substituting the induction result for $Y_V$, a left-end $U$ gives $-(k_B+k_V)\cdot\bar Z_U\,\bar Y_V$ and a right-end $U$ gives $(k_B+k_V)\cdot\bar Z_U\,\bar Y_V$. Multiplying by the overall recursion factor $1/(2\sqrt2\,k_B^2)$ and summing gives eq.~\eqref{eq:NLSM_Y_rec}, which proves eq.~\eqref{eq:lem8}. Predecessor and successor labels are taken in cyclic order throughout this argument, so the same criterion applies to cyclically contiguous subwords crossing $n,1$.

\subsection{\texorpdfstring{The $X$-current relation between BI and NLSM}{The X-current relation between BI and NLSM}}
\label{app:nlsm_x}

\paragraph{Contraction of an $X$ current with an adjacent $Z$ current.}
Let $R\subseteq P$ be a contiguous subword containing $i,j$, and let $Q$ be a nonempty cyclically contiguous subword containing only $Z$ legs and disjoint from $R$. In $Pn$, the last leg of $Q$ immediately precedes the first leg of $R$, whose label is $r_0$. Then $Q\subseteq I_{ji}$. The second line of eq.~\eqref{eq:NLSM_Z_general} gives $T_Q(k_{A,\mu}Z_Q^{\mu\bar\nu})=(\mathbf 1_{j\in A}-\mathbf 1_{r_0\in A})\bar Z_Q^{\bar\nu}$. We now prove eq.~\eqref{eq:NLSM_X_adjacent}.

Let $N=i(i+1)\cdots j$ be the shortest contiguous subword containing both $Y$ legs. We proceed by strong induction on $|R|\ge |N|$.

Substituting eq.~\eqref{eq:BI_X_rec} into the contraction gives
\begin{align}
    &T_{QR\setminus ij} T_{ij} \big( Z_{Q\mu\bar{\nu}} X_R^{\mu\bar{\mu}} \big) \nonumber\\
    &\quad = -\frac{1}{2\sqrt{2}\,k_R^2} T_{QR\setminus ij} T_{ij} Z_{Q\mu\bar{\nu}} \sum_{R=S\sqcup T} \Big[ (k_S^\mu - k_T^\mu) Z_S^{\rho\bar{\sigma}} \big( k_T^{\bar{\mu}} X_{T\rho\bar{\sigma}} - k_{T\bar{\sigma}} X_{T\rho}{}^{\bar{\mu}} \big) \nonumber\\
    &\qquad - (k_{S\rho} + 2k_{T\rho}) Z_S^{\rho\bar{\sigma}} \big( k_{T\bar{\sigma}} X_T^{\mu\bar{\mu}} - k_T^{\bar{\mu}} X_T{}^\mu{}_{\bar{\sigma}} \big) - \underbrace{(2k_{S\rho} + k_{T\rho}) Z_S^{\mu\bar{\sigma}} \big( k_T^{\bar{\mu}} X_T{}^\rho{}_{\bar{\sigma}} - k_{T\bar{\sigma}} X_T^{\rho\bar{\mu}} \big)}_{\text{(I)}} \nonumber\\
    &\qquad + k_S^\mu k_T^{\bar{\mu}} Y_{S\rho} Y_T^\rho + \underbrace{k_S^{\bar{\mu}} k_{T\rho} Y_S^\mu Y_T^\rho - 2 k_{S\rho} k_T^{\bar{\mu}} Y_S^\mu Y_T^\rho}_{\text{(II)}} \Big] + (\text{quartic-vertex terms}) \,.
    \label{eq:BI_X_expand}
\end{align}

The quartic-vertex terms vanish by appendix~\ref{app:ternary}. Group (I) contracts $Z_Q$ with $Z_S$ in the unbarred indices and therefore contains a polarization inner product between $Z$ legs. Group (II) contracts the two $Y$ currents with $Z_Q$ and with a momentum, respectively, and gives zero under $T_{ij}$. Applying $T_S$ to $k_S\cdot Z_S$ also gives zero. When $S$ is contiguous, the two external-leg labels required in eq.~\eqref{eq:NLSM_Z_general} both lie outside $S$, so both coefficients vanish upon contraction with $k_S$.

We next apply eq.~\eqref{eq:NLSM_Z_general} to $Z_S$. If the unbarred index of $Z_S$ contracts with a polarization in $X_T$, the resulting polarization inner product involves $Z$ legs and is eliminated by the insertion operators. If that index contracts with a momentum in $X_T$, there is at most one contraction with a momentum outside $S$. By the argument in appendix~\ref{app:nlsm_z} for pure $Z$ subwords that are not cyclically contiguous, $S$ must be cyclically contiguous within one of $I_{ij},\,I_{ji}$.

\paragraph{\texorpdfstring{Terms with $Z$ and $X$ currents.}{Terms with Z and X currents}}
Assume $i,j\in T$. By linearity, the action of $T_Q$ on $(k_S-k_T)\cdot Z_Q$ can be written as $T_Q(k_S\cdot Z_Q)-T_Q(k_T\cdot Z_Q)$. Taking $A=S$ and $A=T$ in the second line of eq.~\eqref{eq:NLSM_Z_general} gives $-2\bar Z_Q$ only when $r_0\in S$. The contiguity of $S$ then implies $R=ST$. For $k_T\cdot Z_S$ in the second line, if $S$ lies between $i,j$, the label preceding $S$ and $j$ both lie in $T$. If $S$ lies to the left of $i$, the label following $S$ and $j$ both lie in $T$. In both cases, the two coefficients in parentheses in eq.~\eqref{eq:NLSM_Z_general} cancel. If $S$ reaches the right end of $R$, the label following $S$ is outside $R$, and $T_S(k_T\cdot Z_S)=\bar Z_S$, corresponding to $R=TS$.

\paragraph{\texorpdfstring{Contraction of two $Y$ currents.}{Contraction of two Y currents}}
Add the two terms for $(S,T)$ and $(T,S)$ and take $i\in S$ and $j\in T$. In $(k_S^\mu k_T^{\bar\mu}+k_T^\mu k_S^{\bar\mu})Z_{Q\mu\bar\nu}(Y_S\cdot Y_T)$, $T_Q$ gives the coefficients $-\mathbf 1_{r_0\in S}$ and $\mathbf 1_{r_0\in S}$ for the contractions of the two momenta with $Z_Q$, respectively. Thus $r_0\in S$ is required for a contribution. After acting on $Y_S\cdot Y_T$ with $T_{ij}$, the polarization--momentum inner products for the $Z$ legs in $S$ involve only momenta in $S$. Since $j\notin S$, the neighboring labels required by the insertion operators must connect step by step to $i$ in the order of adjacent labels in $Pn$. Thus the entire interval from $r_0$ to $i$ belongs to $S$, and the labels in $S$ to the right of $i$ are consecutive and precede $j$. The labels in $R$ after $j$ belong to $T$, since proceeding from any such label toward $i$ in the corresponding direction would leave $R$. The contributing terms therefore satisfy $R=ST$, and we can apply eq.~\eqref{eq:lem8}.

For $R=N=i(i+1)\cdots j$, the two $Y$ legs are at the two ends of the contiguous subword. Thus, if a term contains a pure $Z$ subcurrent and an $X$ subcurrent containing both $Y$ legs, the pure $Z$ subcurrent cannot occupy either end of $R$. By the argument above, all such contributions vanish and only the contraction of two $Y$ currents survives. Inserting the coefficients from $T_Q$ and using eq.~\eqref{eq:lem8} gives
\begin{align}
    T_{QN\setminus ij} T_{ij} \big( Z_{Q\mu\bar{\nu}} X_N^{\mu\bar{\mu}} \big) &= -\frac{1}{2\sqrt{2}\,k_N^2} \sum_{\substack{N=ST \\ \mathmakebox[2.8em][c]{i\in S, j\in T}}} \Big[ T_Q\big( k_S^\mu Z_{Q\mu\bar{\nu}} k_T^{\bar{\mu}} + k_T^\mu Z_{Q\mu\bar{\nu}} k_S^{\bar{\mu}} \big) \Big] T_{N\setminus ij} T_{ij} (Y_S\cdot Y_T) \nonumber\\
    &= \frac{1}{2\sqrt{2}\,k_N^2} \sum_{\substack{N=ST \\ \mathmakebox[2.8em][c]{i\in S, j\in T}}} \bar{Z}_{Q\bar{\nu}} (k_T^{\bar{\mu}} - k_S^{\bar{\mu}}) \bar{Y}_S \bar{Y}_T = \bar{Z}_{Q\bar{\nu}} \bar{X}_N^{\bar{\mu}} \,,
    \label{eq:BI_X_base}
\end{align}

Assume $|R|>|N|$ and that eq.~\eqref{eq:NLSM_X_adjacent} holds for shorter contiguous subwords labeling $X$ currents and their immediately preceding cyclically contiguous pure $Z$ subwords in $Pn$. Keeping the three classes of terms above and exchanging the names of $S,T$ in the second class gives
\begin{align}
    &T_{QR\setminus ij} T_{ij} \big( Z_{Q\mu\bar{\nu}} X_R^{\mu\bar{\mu}} \big) \nonumber\\*
    &\quad = -\frac{1}{2\sqrt{2}\,k_R^2} T_{QR\setminus ij} T_{ij} Z_{Q\mu\bar{\nu}} \Bigg[ \sum_{\substack{R=ST \\ i,j\in T}} (k_S^\mu - k_T^\mu) Z_S^{\rho\bar{\sigma}} \big( k_T^{\bar{\mu}} X_{T\rho\bar{\sigma}} - k_{T\bar{\sigma}} X_{T\rho}{}^{\bar{\mu}} \big) \nonumber\\*
    &\qquad\quad - \sum_{\substack{R=ST \\ i,j\in S}} 2 k_{S\rho} Z_T^{\rho\bar{\sigma}} \big( k_{S\bar{\sigma}} X_S^{\mu\bar{\mu}} - k_S^{\bar{\mu}} X_S{}^\mu{}_{\bar{\sigma}} \big) + \sum_{\substack{R=ST \\ \mathmakebox[2.8em][c]{i\in S, j\in T}}} \big( k_S^\mu k_T^{\bar{\mu}} + k_T^\mu k_S^{\bar{\mu}} \big) Y_{S\rho} Y_T^\rho \Bigg] \,.
    \label{eq:BI_X_simplified}
\end{align}

The induction hypothesis gives the contractions of $Z_S$ with $X_T$ in the first class and of $Z_Q$ with $X_S$ in the second. For the other pure $Z$ currents, we use the formulas for the two intervals in eq.~\eqref{eq:NLSM_Z_general}. For the contraction of two $Y$ currents we use eq.~\eqref{eq:lem8}. This gives
\begin{align}
    &T_{QR\setminus ij} T_{ij} \Big[ Z_{Q\mu\bar{\nu}} (k_S^\mu - k_T^\mu) Z_S^{\rho\bar{\sigma}} \big( k_T^{\bar{\mu}} X_{T\rho\bar{\sigma}} - k_{T\bar{\sigma}} X_{T\rho}{}^{\bar{\mu}} \big) \Big] = -2 \bar{Z}_{Q\bar{\nu}} \Big( (\bar{Z}_S\cdot\bar{X}_T) k_T^{\bar{\mu}} - (\bar{Z}_S\cdot k_T) \bar{X}_T^{\bar{\mu}} \Big) \,, \\[3pt]
    &T_{QR\setminus ij} T_{ij} \Big[ Z_{Q\mu\bar{\nu}} k_{S\rho} Z_T^{\rho\bar{\sigma}} \big( k_{S\bar{\sigma}} X_S^{\mu\bar{\mu}} - k_S^{\bar{\mu}} X_S{}^\mu{}_{\bar{\sigma}} \big) \Big] = \bar{Z}_{Q\bar{\nu}} \Big( (\bar{Z}_T\cdot k_S) \bar{X}_S^{\bar{\mu}} - (\bar{X}_S\cdot\bar{Z}_T) k_S^{\bar{\mu}} \Big) \,, \\[3pt]
    &T_{QR\setminus ij} T_{ij} \Big[ Z_{Q\mu\bar{\nu}} \big( k_S^\mu k_T^{\bar{\mu}} + k_T^\mu k_S^{\bar{\mu}} \big) Y_{S\rho} Y_T^\rho \Big] = -\bar{Z}_{Q\bar{\nu}} (k_T^{\bar{\mu}} - k_S^{\bar{\mu}}) \bar{Y}_S \bar{Y}_T \,.
\end{align}
Substituting these results into eq.~\eqref{eq:BI_X_simplified} gives
\begin{align}
    &T_{QR\setminus ij} T_{ij} \big( Z_{Q\mu\bar{\nu}} X_R^{\mu\bar{\mu}} \big) = \bar{Z}_{Q\bar{\nu}} \, \frac{1}{\sqrt{2}\,k_R^2} \Bigg[ \sum_{\substack{R=ST \\ i,j\in T}} \Big( k_T^{\bar{\mu}}(\bar{Z}_S\cdot\bar{X}_T) - (\bar{Z}_S\cdot k_T)\bar{X}_T^{\bar{\mu}} \Big) \nonumber\\
    &\qquad + \sum_{\substack{R=ST \\ i,j\in S}} \Big( (\bar{Z}_T\cdot k_S)\bar{X}_S^{\bar{\mu}} - k_S^{\bar{\mu}}(\bar{X}_S\cdot\bar{Z}_T) \Big) + \sum_{\substack{R=ST \\ \mathmakebox[2.8em][c]{i\in S, j\in T}}} \frac{1}{2}(k_T^{\bar{\mu}} - k_S^{\bar{\mu}})\bar{Y}_S\bar{Y}_T \Bigg] = \bar{Z}_{Q\bar{\nu}} \bar{X}_R^{\bar{\mu}} \,,
\end{align}
The last equality uses the NLSM $X$-current recursion~\eqref{eq:NLSM_X_rec}.

Equation~\eqref{eq:BI_NLSM_X} corresponds to the case $R=P$ and $Q=\{n\}$.

Note that, after applying the trace operator $\mathcal T_{ij}$
to $Y_Q\cdot Y_R$ and
$Z_{Q\mu}^{\ \bar\nu}X_R^{\mu\bar\mu}$ and dropping the
terms annihilated by the insertion operators for every
order of insertion, the remaining terms can be written
as a linear combination of products of the form
\[
  \prod_{r=1}^{|Q\cup R|-2}
  \left(
    \epsilon_{\sigma_r}\cdot
    k_{i\sigma_1\cdots\sigma_{r-1}}
  \right),
\]
where $\sigma$ is a permutation of all the $Z$ legs in
$Q\cup R$, and the coefficients are independent of the
polarization vectors. It is easy to verify that the
insertion operators corresponding to different orders of
insertion that produce the same color ordering give the
same result when acting on each of these products.
Therefore, the transmutation operators obtained from
different orders of insertion are equivalent in the
above multiparticle-current relations.

\subsection{\texorpdfstring{The pure $Z$-current relation between BI and SG}{The pure Z-current relation between BI and SG}}
\label{app:sg_z}

We prove eq.~\eqref{eq:BI_SG_Z} by induction on $|M|$. For $M=\{a\}$, the single-particle boundary conditions of BI and SG and the definition of the longitudinal operator give
\begin{equation}
\begin{aligned}
\mathcal L_a^N
\left(k_{A,\mu}Z_a^{\mu\bar\nu}\right)
=
\sum_{b\in A\setminus\{a\}}
(k_a\cdot k_b)k_a^{\bar\nu}=
k_{A\setminus\{a\},\mu}
\hat Z_a^{\mu\bar\nu}.
\end{aligned}
\end{equation}

Assume $|M|>1$ and that eq.~\eqref{eq:BI_SG_Z} holds for every nonempty proper subset $S\subsetneq M$ and any label set $B$ satisfying $S\subseteq B\subseteq N$.

We substitute the BI $Z$-current recursion~\eqref{eq:BI_Z_rec} into the left-hand side of eq.~\eqref{eq:BI_SG_Z}. By appendix~\ref{app:ternary}, the quartic-vertex contributions and the terms in which two $Z$ subcurrents are contracted directly in the first set of Lorentz indices vanish under the longitudinal operator.

For the remaining ordered partitions $M=Q\sqcup R$, the induction hypothesis gives
\begin{equation*}
\begin{aligned}
\mathcal L_Q^N
\left(k_{M,\rho}Z_Q^{\rho\bar\sigma}\right)
=k_{R,\rho}\hat Z_Q^{\rho\bar\sigma},\quad
\mathcal L_Q^N
\left(k_{Q,\rho}Z_Q^{\rho\bar\sigma}\right)
=0.
\end{aligned}
\end{equation*}

Since $k_Q+2k_R=2k_M-k_Q$, linearity of the longitudinal operator gives
\begin{equation*}
\mathcal L_Q^N
\left((k_Q+2k_R)_\rho
Z_Q^{\rho\bar\sigma}\right)
=
2k_{R,\rho}\hat Z_Q^{\rho\bar\sigma}.
\end{equation*}

We also have
\begin{equation*}
\mathcal L_R^N
\left(k_{A,\mu}Z_R^{\mu\bar\nu}\right)
=
k_{A\setminus R,\mu}
\hat Z_R^{\mu\bar\nu}.
\end{equation*}

Substituting these results into the BI recursion~\eqref{eq:BI_Z_rec} gives
\begin{equation*}
\begin{aligned}
\mathcal L_M^N
\left(k_{A,\mu}Z_M^{\mu\bar\nu}\right)=
\frac{1}{\sqrt{2}k_M^2}
\sum_{M=Q\sqcup R}
k_{M,\bar\sigma}
k_{R,\rho}
k_{A\setminus R,\mu}
\left(
\hat Z_Q^{\rho\bar\sigma}
\hat Z_R^{\mu\bar\nu}
-
\hat Z_Q^{\rho\bar\nu}
\hat Z_R^{\mu\bar\sigma}
\right).
\end{aligned}
\end{equation*}

Using $M=Q\sqcup R$ and $M\subseteq A$, we obtain
\begin{equation*}
k_{A\setminus R}
=
k_{A\setminus M}+k_Q.
\end{equation*}

The sum containing $k_Q$ is
\begin{equation*}
\begin{aligned}
\sum_{M=Q\sqcup R}
k_{M,\bar\sigma}k_{R,\rho}k_{Q,\mu}
\left(
\hat Z_Q^{\rho\bar\sigma}
\hat Z_R^{\mu\bar\nu}
-
\hat Z_Q^{\rho\bar\nu}
\hat Z_R^{\mu\bar\sigma}
\right)
=0.
\end{aligned}
\end{equation*}

Indeed, interchanging $Q$ and $R$ in the sum over ordered partitions and then relabeling the dummy indices $\rho$ and $\mu$ shows that the two terms in parentheses cancel. This cancellation requires no transversality condition on $\hat Z_Q$ or $\hat Z_R$.

Hence
\begin{equation}
\begin{aligned}
\mathcal L_M^N
\left(k_{A,\mu}Z_M^{\mu\bar\nu}\right)&=
\frac{k_{A\setminus M,\mu}}
{\sqrt{2}k_M^2}
\sum_{M=Q\sqcup R}
k_{M,\bar\sigma}k_{R,\rho}
\left(
\hat Z_Q^{\rho\bar\sigma}
\hat Z_R^{\mu\bar\nu}
-
\hat Z_Q^{\rho\bar\nu}
\hat Z_R^{\mu\bar\sigma}
\right)=
k_{A\setminus M,\mu}
\hat Z_M^{\mu\bar\nu}.
\end{aligned}
\end{equation}

The last equality follows by exchanging $Q,R$ in the ordered partitions and applying the SG $Z$-current recursion~\eqref{eq:SG_Z_rec}. This completes the induction.

\subsection{\texorpdfstring{The $X$-current relation between BI and SG}{The X-current relation between BI and SG}}
\label{app:sg_x}

We use the notation in eq.~\eqref{eq:lem14} for $Q,R$, the two $Y$ legs $i,j$, and $W=Q\cup R$.

We use strong induction on $|R|$. The base case is $R=\{i,j\}$. Both single-particle subcurrents are $Y$ currents. Once $T_{ij}$ acts on eq.~\eqref{eq:BI_X_rec}, only the term $Y_S\cdot Y_T$ contributes. Thus
\begin{equation}
    \mathcal L_{W\setminus\{i,j\}}^W T_{ij} \big( Z_{Q\mu\bar{\nu}} X_R^{\mu\bar{\mu}} \big) = -\frac{1}{2\sqrt{2}\,k_R^2} \sum_{\substack{R=S\sqcup T}} \Big( \mathcal L_Q^W \big(k_S^\mu Z_{Q\mu\bar{\nu}}\big) k_T^{\bar{\mu}} \Big) \Big( \mathcal L_{R\setminus\{i,j\}}^W T_{ij} (Y_{S\rho} Y_T^\rho) \Big) \,.
\end{equation}
Applying eqs.~\eqref{eq:BI_SG_Z} and~\eqref{eq:BI_SG_Y_product} to the two factors, respectively, gives
\begin{equation}
    \mathcal L_{W\setminus\{i,j\}}^W T_{ij} \big( Z_{Q\mu\bar{\nu}} X_R^{\mu\bar{\mu}} \big) = -\frac{1}{2\sqrt{2}\,k_R^2} \sum_{R=S\sqcup T} \hat{Z}_{Q\mu\bar{\nu}} k_S^\mu k_T^{\bar{\mu}} \hat{Y}_S \hat{Y}_T \,.
    \label{eq:BI_SG_X_base1}
\end{equation}
Substituting $P=R=\{i,j\}$ into the SG recursion~\eqref{eq:SG_X_rec} gives
\begin{equation}
    \hat{Z}_{Q\mu\bar{\nu}} \hat{X}_R^{\mu\bar{\mu}} = -\frac{1}{4\sqrt{2}\,k_R^2} \sum_{R=S\sqcup T} \hat{Z}_{Q\mu\bar{\nu}} (k_S^\mu - k_T^\mu) k_T^{\bar{\mu}} \hat{Y}_S \hat{Y}_T \,.
\end{equation}
We compare these two equations using $2k_S^\mu k_T^{\bar\mu}-(k_S^\mu-k_T^\mu)k_T^{\bar\mu}=k_R^\mu k_T^{\bar\mu}$. Since $\hat Y_S\hat Y_T$ is symmetric under exchange of $S,T$, we can replace $k_R^\mu k_T^{\bar\mu}$ with $\tfrac12 k_R^\mu k_R^{\bar\mu}$ inside the sum. This gives
\begin{equation}
\begin{aligned}[b]
    \mathcal L_{W\setminus\{i,j\}}^W T_{ij} \big( Z_{Q\mu\bar{\nu}} X_R^{\mu\bar{\mu}} \big) &= \hat{Z}_{Q\mu\bar{\nu}} \left( \hat{X}_R^{\mu\bar{\mu}} - \frac{k_R^\mu k_R^{\bar{\mu}}}{8\sqrt{2}\,k_R^2} \sum_{R=S\sqcup T} \hat{Y}_S \hat{Y}_T \right) = \hat{Z}_{Q\mu\bar{\nu}} \hat{X}_R^{\mu\bar{\mu}} + \frac{k_R^\mu \hat{Z}_{Q\mu\bar{\nu}}}{k_R^2} \Gamma_R^{\bar{\mu}} \,,
\end{aligned}
\end{equation}
The final step follows from eq.~\eqref{eq:Gamma_SG_rec} with $P=R$, for which the sum containing $i,j\in B$ is empty.

Assume $|R|>2$ and that eq.~\eqref{eq:lem14} holds for all proper subsets $T\subsetneq R$ containing $i,j$ and all pure $Z$ subcurrents whose label sets are disjoint from $T$. The quartic-vertex terms and groups (I) and (II) in eq.~\eqref{eq:BI_X_expand} vanish by the polarization-inner-product argument in appendix~\ref{app:nlsm_x}. By eq.~\eqref{eq:BI_SG_Z},
\[
\mathcal L_S^W
\left(k_{S,\rho}Z_S^{\rho\bar\sigma}\right)=0.
\]
This term therefore vanishes directly under the action of the longitudinal operator. In the sum below, terms containing $X_T$, $\hat X_T$, or $\Gamma_T$ are restricted to $i,j\in T$. A product of two $Y$ currents contributes only if $i$ and $j$ lie in different members of the partition $S,T$. Thus
\begin{align}
    &\mathcal L_{W\setminus\{i,j\}}^W T_{ij} \big( Z_{Q\mu\bar{\nu}} X_R^{\mu\bar{\mu}} \big) = -\frac{1}{2\sqrt{2}\,k_R^2} \mathcal L_{W\setminus\{i,j\}}^W T_{ij} Z_{Q\mu\bar{\nu}} \sum_{R=S\sqcup T} \Big[ (k_S^\mu - k_T^\mu) Z_S^{\rho\bar{\sigma}} \nonumber\\*
    &\qquad \big( k_T^{\bar{\mu}} X_{T\rho\bar{\sigma}} - k_{T\bar{\sigma}} X_{T\rho}{}^{\bar{\mu}} \big) - 2 k_{T\rho} Z_S^{\rho\bar{\sigma}} \big( k_{T\bar{\sigma}} X_T^{\mu\bar{\mu}} - k_T^{\bar{\mu}} X_T{}^\mu{}_{\bar{\sigma}} \big) + k_S^\mu k_T^{\bar{\mu}} Y_{S\rho} Y_T^\rho \Big] \,.
\end{align}
We apply eq.~\eqref{eq:BI_SG_Z} to the pure $Z$ subcurrent. Using $R=S\sqcup T$ and linearity of the longitudinal operator gives
\[
\mathcal L_S^W\left(k_{T,\rho}Z_S^{\rho\bar\sigma}\right)
=
\mathcal L_S^W\left(k_{R,\rho}Z_S^{\rho\bar\sigma}\right)
-
\mathcal L_S^W\left(k_{S,\rho}Z_S^{\rho\bar\sigma}\right)
=
k_{T,\rho}\hat Z_S^{\rho\bar\sigma}.
\]
In the first term, $k_S^\mu-k_T^\mu$ is the momentum coefficient that does not contract with $Z_S$. Applying eq.~\eqref{eq:BI_SG_Y_product} to the contraction of the two $Y$ currents and the induction hypothesis~\eqref{eq:lem14} to the $X$ subcurrent containing both $Y$ legs gives
\begin{align}
\begin{aligned}
&\mathcal L_{W\setminus\{i,j\}}^W\mathcal T_{ij}
\left(Z_{Q,\mu\bar\nu}X_R^{\mu\bar\mu}\right)\\
&=-\frac{\hat Z_{Q,\mu\bar\nu}}
{2\sqrt2\,k_R^2}
\Bigg\{
\sum_{\substack{R=S\sqcup T\\i,j\in T}}
\hat Z_S^{\rho\bar\sigma}
\Bigg[
(k_S^\mu-k_T^\mu)
\Bigg(
k_T^{\bar\mu}
\left(
\hat X_{T,\rho\bar\sigma}
+\frac{k_{T,\rho}}{k_T^2}\Gamma_{T,\bar\sigma}
\right)-
k_{T,\bar\sigma}
\left(
\hat X_{T,\rho}{}^{\bar\mu}
+\frac{k_{T,\rho}}{k_T^2}\Gamma_T^{\bar\mu}
\right)
\Bigg)\\
&\quad-2k_{T,\rho}
\Bigg(
k_{T,\bar\sigma}
\left(
\hat X_T^{\mu\bar\mu}
+\frac{k_T^\mu}{k_T^2}\Gamma_T^{\bar\mu}
\right)-
k_T^{\bar\mu}
\left(
\hat X_T^\mu{}_{\bar\sigma}
+\frac{k_T^\mu}{k_T^2}\Gamma_{T,\bar\sigma}
\right)
\Bigg)
\Bigg]+
\sum_{\substack{R=S\sqcup T\\
i,j\text{, one per }S,T}}
k_S^\mu k_T^{\bar\mu}\hat Y_S\hat Y_T
\Bigg\}.
\end{aligned}
\label{eq:BI_SG_X_step}
\end{align}

We first collect the terms containing $\Gamma_T$. They combine, using $k_S+k_T=k_R$, to give
\[
k_R^\mu\hat Z_S^{\rho\bar\sigma}
\frac{k_{T,\rho}}{k_T^2}
\left(
k_T^{\bar\mu}\Gamma_{T,\bar\sigma}
-k_{T,\bar\sigma}\Gamma_T^{\bar\mu}
\right).
\]

For the terms containing $\hat X_T$, we write $k_S^\mu-k_T^\mu$ as
$k_R^\mu-2k_T^\mu$.
The part proportional to $k_R^\mu$ and the $\Gamma_T$ terms above together give the first sum in eq.~\eqref{eq:Gamma_SG_rec}.

The four remaining terms are
\[
\begin{aligned}
2\hat Z_S^{\rho\bar\sigma}\Big[
k_T^\mu k_{T,\bar\sigma}
\hat X_{T,\rho}{}^{\bar\mu}
+k_{T,\rho}k_T^{\bar\mu}
\hat X_T^\mu{}_{\bar\sigma}-k_T^\mu k_T^{\bar\mu}
\hat X_{T,\rho\bar\sigma}
-k_{T,\rho}k_{T,\bar\sigma}
\hat X_T^{\mu\bar\mu}
\Big].
\end{aligned}
\]

These four terms agree term by term with the $\hat Z_S\hat X_T$ terms in the SG $X$-current recursion relation~\eqref{eq:SG_X_rec}.

For the contributions of the two $Y$ currents, using invariance of the ordered partitions under exchange of $S,T$ gives
\[
\begin{aligned}
-\frac{k_R^\mu}{4\sqrt2\,k_R^2}
\sum_{\substack{R=S\sqcup T\\
i,j\text{, one per }S,T}}
k_T^{\bar\mu}\hat Y_S\hat Y_T=-\frac{k_R^\mu k_R^{\bar\mu}}
{8\sqrt2\,k_R^2}
\sum_{\substack{R=S\sqcup T\\
i,j\text{, one per }S,T}}
\hat Y_S\hat Y_T.
\end{aligned}
\]
This gives the second sum for $\Gamma_R^{\bar\mu}$ in eq.~\eqref{eq:Gamma_SG_rec}.

Subtracting the SG X-current recursion relation \eqref{eq:SG_X_rec} from the transmuted BI recursion terms leaves precisely the contribution given by the recursion for $\Gamma_R^{\bar\nu}$. Thus
\begin{equation}
\begin{aligned}
\mathcal L_{W\setminus\{i,j\}}^W
\mathcal T_{ij}
\left(
Z_Q^{\rho\bar\sigma}
X_{R,\rho}{}^{\bar\nu}
\right)=
\hat Z_Q^{\rho\bar\sigma}
\hat X_{R,\rho}{}^{\bar\nu}
+
\frac{k_{R,\rho}\hat Z_Q^{\rho\bar\sigma}}
{k_R^2}\Gamma_R^{\bar\nu}.
\end{aligned}
\end{equation}

\nocite{Edison:2023qvg,Carrasco:2023emu,Preucil:2019sgloop}
\bibliographystyle{JHEP}
\bibliography{references}

\end{document}